\documentclass[11pt,a4paper]{article}
\usepackage[margin=25mm]{geometry}
\usepackage{amsmath,amssymb,amsthm}
\theoremstyle{definition}
\newtheorem{theorem}{Theorem}[section]
\newtheorem{proposition}[theorem]{Proposition}
\newtheorem{lemma}[theorem]{Lemma}
\newtheorem{corollary}[theorem]{Corollary}
\usepackage{microtype,needspace}
\usepackage{hyperref}
\hypersetup{pdftitle={Procedures, Predictive Responses, and Quantum Evolution}}
\numberwithin{equation}{section}
\newcommand{\proofstep}[1]{\par\Needspace{6\baselineskip}\medskip\textbf{#1}\par}
\title{Procedures, Predictive Responses, and Quantum Evolution}
\author{Jason Doukas}
\date{}

\begin{document}
\maketitle
\begin{abstract}
	In the stochastic--quantum correspondence, the unitary lift of an individual stochastic kernel is generally not unique. The stochastic probabilities associated with compositions of experimental procedures provide additional constraints on the choice of these lifts. We formulate a procedure as a finite-duration trajectory of an externally controlled environmental configuration. Procedures are identified when their system probabilities agree in every preceding and subsequent procedure context. Concatenation makes these classes a monoid, with the class of the empty procedure as identity. Its action on response functions collecting all continuation predictions provides a common linear update without assuming Markovian configuration dynamics. When the response space is finite-dimensional, continuity of the contextual stochastic probabilities gives a continuous generator and a forward evolution equation. When every procedure admits an operational inverse, the monoid is a group. We prove that a compatible projective unitary representation of this group induces a fixed linear isomorphism between the response space and the real span of the realized density matrices. This encoding reproduces all permitted continuation probabilities and transfers the common update to unitary conjugation. The density matrix thus constitutes a sufficient state for predicting the system's response to any subsequent procedure. Under this encoding, the response evolution equation implies von Neumann evolution with a continuous, configuration-dependent Hamiltonian, without additional regularity assumptions on the initially chosen unitary lifts.
\end{abstract}
\section{Introduction}

\label{sec:introduction}

The stochastic--quantum correspondence provides a new ontic interpretation of quantum mechanics in terms of general stochastic processes on configuration spaces~\cite{Barandes2025,Barandes2025Indivisible}. Its extension to compatible quantum-channel lifts and stochastic realizers was developed in Ref.~\cite{Doukas2026}. Non-Markovianity is essential to the general correspondence because, for some quantum evolutions, reproducing the configuration probabilities on the system's configuration space requires a non-Markovian stochastic process.

In subsequent work~\cite{DoukasPhaseInformation}, it was shown that probing the phase-sensitive predictive information of a lifted state requires varying the experimental continuation and examining the resulting system configuration probabilities. A stochastic description of these experiments must therefore allow a family of \emph{context-dependent stochastic processes}, whose continuation probabilities depend on the experimental procedures applied to the system.

In the lifted description, while varying the subsequent procedure allows us to probe a quantum state, varying both the preceding and subsequent procedures allows us to probe a quantum channel. To see how this familiar observation is expressed in terms of configuration probabilities, let \(\mathcal E_2\) be the completely positive trace-preserving (CPTP) map representing the procedure of interest, and let \(\rho(t)\) be its input state. Suppose a preceding procedure, represented by the CPTP map \(\mathcal E_1\), prepares this state from a diagonal initial distribution, so that
\begin{equation}
\rho(t)=\mathcal E_1(\rho(0)),
\qquad
\rho(0)=\sum_i p_0(i)P^i,
\end{equation}
where \(P^i=|i\rangle\langle i|\) are the configuration projectors. Let \(\{E^j\}_{j=1}^N\) be a positive operator-valued measure (POVM). Its probabilities can be obtained through a subsequent operation
\begin{equation}
\mathcal E_3(Q)
=
\sum_j \operatorname{Tr}(E^jQ)\,P^j
\end{equation}
followed by a configuration-basis readout. Consequently,
\begin{equation}
\operatorname{Tr}\!\left(E^j\mathcal E_2(\rho(t))\right)
=
\operatorname{Tr}\!\left[
P^j
(\mathcal E_3\circ\mathcal E_2\circ\mathcal E_1)(\rho(0))
\right].
\end{equation}
The right-hand side involves only a diagonal initial preparation and a final configuration probability. In particular, for an initial configuration \(i\), define
\begin{equation}
\Gamma_{\mathcal E_3\circ\mathcal E_2\circ\mathcal E_1}(j\mid i)
=
\operatorname{Tr}\!\left[
P^j
(\mathcal E_3\circ\mathcal E_2\circ\mathcal E_1)(P^i)
\right].
\end{equation}
For an initial distribution \(p_0\), the final probabilities are therefore
\begin{equation}
p_{\mathcal E_3\circ\mathcal E_2\circ\mathcal E_1}(j)
=
\sum_i
\Gamma_{\mathcal E_3\circ\mathcal E_2\circ\mathcal E_1}(j\mid i)\,p_0(i).
\label{eq:three-context-prob}
\end{equation}

Varying \(\mathcal E_1\) and \(\mathcal E_3\) probes the intervening operation \(\mathcal E_2\) through these system configuration probabilities. The operation is probed within an experimental context of the form
\begin{equation}
\underbrace{\mathcal E_1}_{\substack{
		\text{preceding procedure}\\
		\text{(preparation)}
}}
\;\longrightarrow\;
\underbrace{\mathcal E_2}_{\text{procedure of interest}}
\;\longrightarrow\;
\underbrace{\mathcal E_3}_{\substack{
		\text{subsequent procedure}\\
		\text{(measurement readout)}
}}.
\end{equation}
Varying the preceding procedure changes the input state supplied to \(\mathcal E_2\), while varying the subsequent procedure changes the readout of its output. When the available preparations and readouts are informationally complete, the resulting configuration probabilities determine the entire channel \(\mathcal E_2\).

The preceding construction describes an experimental context through the quantum maps associated with its constituent procedures. To formulate context-dependent stochastic processes directly, we need a description of the experimental context that is independent of its quantum representation.

In Ref.~\cite{DoukasPhaseInformation}, a physical interpretation of context was introduced. An experimenter controls a system by prescribing its environment over time, employing apparatus, probes, controls, and other devices that interact with the system and influence its dynamics. We abstract these distinctions into configurations of the system's environment. We call an instantaneous configuration of the environment an \emph{environmental setting}. Prescriptions for how these settings vary over time provide the physical labels for the family of context-dependent stochastic processes.

Even when the environment is held at a fixed setting, the final state of the system can depend on how long that setting is maintained. This motivates defining an \emph{experimental procedure} as an environmental configuration trajectory over a finite interval of elapsed time.

Different settings and durations can, however, produce the same finite evolution. For example, a constant Hamiltonian acting for a duration \(\tau\) produces the same unitary evolution as a Hamiltonian with twice the energy scale acting for half that duration:
\begin{equation}
e^{-iH\tau/\hbar}
=
e^{-i(2H)(\tau/2)/\hbar}.
\end{equation}
More generally, different environmental trajectories and durations may produce the same observable effects. The physical prescriptions differ, although their resulting action agrees. 

Which procedures should then count as equivalent?

As shown in Ref.~\cite{DoukasPhaseInformation}, two procedures represented by unitaries \(U_X\) and \(U_Y\) can have identical isolated stochastic kernels,
\begin{equation}
\Gamma=[U_X]_\odot=[U_Y]_\odot,
\end{equation}
yet be distinguished by the same continuation, represented by the unitary \(U_V\):
\begin{equation}
[U_VU_X]_\odot\ne[U_VU_Y]_\odot.
\end{equation}
Here \([A]_\odot\) denotes the entrywise squared modulus in the configuration basis. Equality of the isolated kernels therefore does not establish operational equivalence.

Operationally, two procedures are \emph{equivalent} if, for every initial configuration, no choice of preceding and subsequent procedures allows us to distinguish them through the system's configuration probabilities. Their physical implementations may be distinguished by the apparatus used or the elapsed duration, but their system statistics agree.  Each experiment is read out at its own endpoint.

This notion is consistent with the quantum construction in Eq.~\eqref{eq:three-context-prob}, where preceding procedures vary the preparation and subsequent procedures vary the readout. Even a complete reconstruction of \(\mathcal E_2\) leaves open which experimental setup realized the channel, how the system evolved during the procedure, and how long the procedure lasted.

A \emph{neutral procedure} leaves the system's configuration probabilities unchanged when inserted between any preceding and subsequent procedures. Its duration need not be zero.

Reversibility raises a related question. Suppose an experimental arrangement of devices acts on a system and produces some effect. What would it mean to take the ``inverse''? The arrangement itself has no intrinsic notion of an inverse. The meaningful question is whether another arrangement, applied over a suitable duration, can undo the original evolution. The notion of an inverse therefore has an operational meaning at the level of procedures, rather than instantaneous environmental settings.

A procedure is an \emph{inverse} of another if performing the two, in either order, is equivalent to a neutral procedure.

In this paper, we formalize these ideas. Procedures compose by concatenation, and their equivalence classes form a monoid with the class of the neutral procedure as identity. If every procedure admits an operational inverse, this monoid is a group.

Section~\ref{sec:procedures} defines procedures, their composition, and the operational procedure monoid. Section~\ref{sec:responses} collects continuation predictions into response functions and establishes their common linear update. Section~\ref{sec:response-time} develops the continuous-time evolution equation for the response and identifies the continuity assumptions on the stochastic probabilities that justify it. Section~\ref{sec:quantum-lift} specializes to a reversible procedure family and establishes a predictive density-matrix encoding under a compatible projective unitary representation. Section~\ref{sec:von-neumann} develops the corresponding Hamiltonian evolution, justified by the same probability-level regularity. Rigorous proofs of these results and a counterexample to joint compatibility appear in the appendices.

\section{From environmental configurations to procedures}
\label{sec:procedures}

The system is controlled by the environmental configuration. We call an instantaneous configuration of the environment a \textbf{setting}. If the possible configurations form a set \(\Lambda\), the setting at time \(t\) is
\begin{equation}
\lambda(t)\in\Lambda.
\end{equation}
A \textbf{procedure} is an environmental trajectory \(\alpha:[0,\tau_\alpha)\to\Lambda\), parametrized by elapsed time from its start. Its duration \(\tau_\alpha\geq0\) is the length of its domain. Holding a configuration fixed for different durations gives distinct procedures because their domains differ. Let \(\mathcal P\) be the family of procedures under consideration. We include the formal empty procedure \(\varnothing\), the trajectory with domain \([0,0)\), which represents no inserted evolution.

Procedures compose by concatenation. The composite \(\beta\star\alpha\) is the trajectory obtained by applying \(\alpha\) and then \(\beta\).
\begin{equation}
\begin{aligned}
\beta\star\alpha\colon [0,\tau_\alpha+\tau_\beta)&\longrightarrow\Lambda,\\
(\beta\star\alpha)(t)&=
\begin{cases}
\alpha(t),&0\le t<\tau_\alpha,\\
\beta(t-\tau_\alpha),&\tau_\alpha\le t<\tau_\alpha+\tau_\beta
\end{cases}
.
\end{aligned}
\end{equation}
We assume this trajectory belongs to \(\mathcal P\) whenever \(\alpha,\beta\in\mathcal P\). At this stage we impose no continuity requirement on the environmental setting as a function of time. For example, if \(\alpha\) holds the environment at \(\lambda_1\) and \(\beta\) holds it at a different setting \(\lambda_2\), then \(\beta\star\alpha\) is a single procedure in which the setting switches from \(\lambda_1\) to \(\lambda_2\) at time \(\tau_\alpha\).

Fix a system with configurations \(1,\ldots,N\). To each procedure \(\alpha\in\mathcal P\), we assign a column-stochastic matrix \(\Gamma_\alpha\). Its entry \(\Gamma_\alpha(j\mid i)\) is the probability of finding the system in configuration \(j\) at the end of \(\alpha\) when it was initially prepared in configuration \(i\).

These are probabilities of the \textbf{system}, evolving under the externally prescribed environment.

For the empty procedure, we set \(\Gamma_\varnothing=I_N\).

The kernel of a composite procedure describes the complete experiment. We do not assume \(\Gamma_{\beta\star\alpha}=\Gamma_\beta\Gamma_\alpha\): the system's configuration distribution after \(\alpha\) may not contain everything needed to predict its response to \(\beta\). The framework therefore accommodates non-Markovian configuration dynamics.

We identify two procedures when their endpoint kernels agree in every preceding and subsequent context:
\begin{equation}
\alpha\sim\beta
\quad\Longleftrightarrow\quad
\Gamma_{\zeta\star\alpha\star\gamma}
=\Gamma_{\zeta\star\beta\star\gamma}
\quad\text{for all }\gamma,\zeta\in\mathcal P.
\end{equation}
Their durations may differ; each complete experiment is compared at its own endpoint.

A \textbf{neutral procedure} \(\varepsilon\) is one that can be inserted into any experiment without changing its probabilities:
\begin{equation}
\Gamma_{\zeta\star\varepsilon\star\gamma}
=\Gamma_{\zeta\star\gamma}
\quad\text{for every }\gamma,\zeta.
\end{equation}
Hence, a procedure \(\varepsilon\) is neutral exactly when \(\varepsilon\sim\varnothing\). A neutral procedure can have positive duration.

Equality of rooted kernels alone need not imply operational equivalence. In particular, \(\Gamma_\alpha=I_N\) does not establish that \(\alpha\) is neutral. The equality must persist after composition with every preceding and subsequent procedure.

Concatenation gives an associative product on the equivalence classes, with the neutral class as identity (Appendix~\ref{app:operational}, Proposition~\ref{prop:operational-monoid}). Such a structure is a \textbf{monoid}. We write \(M=\mathcal P/{\sim}\) and label procedures by Greek letters and their classes by lower-case Latin letters, so \(a=[\alpha]\), \(b=[\beta]\), and \(e=[\varepsilon]\). Then
\begin{equation}
ba=[\beta\star\alpha],\qquad ea=ae=a.
\end{equation}
For \(a=[\alpha]\), write \(\Gamma_a:=\Gamma_\alpha\), independent of the chosen representative. In particular, \(\Gamma_e=\Gamma_\varnothing=I_N\).

A procedure \(\alpha\) has an \textbf{operational inverse} if a procedure \(\alpha^{-1}\in\mathcal P\) undoes it in both orders,
\begin{equation}
\alpha^{-1}\star\alpha\sim\varnothing,\qquad
\alpha\star\alpha^{-1}\sim\varnothing.
\end{equation}
Explicitly, this requires
\begin{equation}
\Gamma_{\zeta\star\alpha^{-1}\star\alpha\star\gamma}
=\Gamma_{\zeta\star\gamma}
=\Gamma_{\zeta\star\alpha\star\alpha^{-1}\star\gamma}
\quad\text{for every }\gamma,\zeta.
\end{equation}
An inverse procedure may also have a different duration from the procedure it undoes.

If \(\alpha\) has an operational inverse, then \(a=[\alpha]\) and \(a^{-1}=[\alpha^{-1}]\) satisfy \(a^{-1}a=aa^{-1}=e\). When every procedure admits an inverse, the entire monoid is a group, which we denote by \(G\). Reversibility in this sense is an empirical assumption about the procedure family.

\section{A common update for complete predictions}
\label{sec:responses}

After an initial configuration \(i\) and a procedure class \(g\in M\), collect the probabilities for every possible continuation \(r\in M\):
\begin{equation}
x_{i,g}(r,j):=\Gamma_{rg}(j\mid i).
\end{equation}
This \textbf{response function} records what any later procedure \(r\) would reveal through the final system readout \(j\). The response function is not indexed by physical time: different procedures may have different durations, and even procedures belonging to the same equivalence class need not have the same duration. The predictions collected in the response function therefore need not refer to a common future time.

The key observation is that the response function contains predictions for all possible continuations, including composite procedures. Thus, after appending \(h\), the prediction for a continuation \(r\) is already contained in the original response function as the prediction for \(rh\). To update the response, we therefore evaluate the original function at this composite continuation.

By associativity,
\begin{equation}
x_{i,hg}(r,j)
=\Gamma_{r(hg)}(j\mid i)
=\Gamma_{(rh)g}(j\mid i)
=x_{i,g}(rh,j).
\end{equation}
Consequently, there is a common update
\begin{equation}
(A_hx)(r,j):=x(rh,j),\qquad
A_hx_{i,g}=x_{i,hg}.
\end{equation}
The rule \(r\mapsto rh\) depends only on \(h\), so the same update applies to every initial preparation \(i\) and preceding procedure class \(g\). Identical response functions remain identical after the update.

Let \(V\) be the real vector space spanned by these responses. In Proposition~\ref{prop:response-action}, Appendix~\ref{app:response-action}, we prove that the updates \(A_h\) are linear and that \(h\mapsto A_h\) defines a linear representation of the monoid \(M\) on \(V\), satisfying
\begin{equation}
	A_hA_g=A_{hg},\qquad A_e=I_V.
\end{equation}
For any operationally reversible class \(g\), these identities give \(A_{g^{-1}}=(A_g)^{-1}\).

By linearity, the update operators preserve mixtures and all linear relations between responses.

We call a response physical if it belongs to the convex hull of the generating responses \(x_{i,g}\), that is, if it can be expressed as
\begin{equation}
	x=\sum_{\ell}p_\ell x_{i_\ell,g_\ell},
	\qquad p_\ell\geq 0,\qquad \sum_{\ell}p_\ell=1,
\end{equation}
where the sum is finite. Such responses describe probabilistic mixtures of initial preparations and procedure histories. The full vector space \(V\) also contains real linear combinations that need not represent physical probabilities.

Thus, both a sufficient state for future predictions (the response function) and a common linear update rule for this state (\(A_h\)) arise directly from the stochastic description, without introducing quantum states or channels. This holds even for non-Markovian systems in which predicting the outcome of a continuation requires information beyond the current marginal distribution over configurations. In Section~\ref{sec:quantum-lift} we consider the quantum specialization of this framework for generally non-Markovian processes, asking when the responses of a reversible procedure family admit a density-matrix encoding with updates given by unitary conjugation.

\section{Continuous-time response evolution}
\label{sec:response-time}
The procedure framework developed above describes the possible ways in which the environment of a stochastic system may be prescribed. We now consider the controlled evolution of the system along a particular environmental trajectory \(\lambda(t)\). We assume that each time segment of the continuous trajectory \(\lambda\)
is a procedure in \(\mathcal P\).

At elapsed time \(t\), the procedure applied so far is the restriction
\begin{equation}
	\alpha_t=\lambda|_{[0,t)}.
\end{equation}
The domain of \(\alpha_t\) gives its duration \(t\), and \(\alpha_0=\varnothing\). Write \(a_t=[\alpha_t]\). 

For an initial configuration \(i\), the response at time \(t\) is therefore
\begin{equation}
x_i(t):=x_{i,a_t},
\qquad
x_i(t)(r,j)=\Gamma_{ra_t}(j\mid i).
\end{equation}
It collects predictions for every possible future continuation $r$. These continuations may have different durations, so their predictions need not refer to a common future time. As the historical procedure is extended over time, the response changes while remaining a function of the same continuation classes \(r\in M\).

Suppose now that the response space \(V\) is finite-dimensional, with \(\dim V=D\). There then exists a basis of response functions \(\{v_1,\ldots,v_D\}\) such that every element \(x\in V\) can be expressed uniquely as
\begin{equation}
x=\sum_{k=1}^D c_k v_k,\qquad c_k\in\mathbb R.
\end{equation}
Thus, although there may be infinitely many distinct response functions, each is specified by a finite number of real coefficients.

For a continuously varying environmental configuration \(\lambda(t)\), let the procedure corresponding to the segment between \(s\) and \(t\) be
\begin{equation}
	\alpha_{t,s}:[0,t-s)\longrightarrow\Lambda,
	\qquad
	\alpha_{t,s}(v)=\lambda(s+v).
\end{equation}
Here \(v\) measures elapsed time from the start of that segment. Using the prefix procedures defined earlier, the full trajectory up to \(t\) decomposes as
\begin{equation}
	\alpha_t(u)=
	\begin{cases}
		\alpha_s(u),&0\le u<s,\\
		\alpha_{t,s}(u-s),&s\le u<t.
	\end{cases}
\end{equation}
Thus \(\alpha_t=\alpha_{t,s}\star\alpha_s\).

Define the response update associated with the segment by
\begin{equation}
	A(t,s):=A_{[\alpha_{t,s}]}.
\end{equation}
In particular, \(A(s,0)=A_{[\alpha_s]}\) and \(A(t,0)=A_{[\alpha_t]}\). Applying the composition identity \(A_hA_g=A_{hg}\) established in Section~\ref{sec:responses} gives
\begin{equation}
	\begin{aligned}
		A(t,s)A(s,0)
		&=A_{[\alpha_{t,s}][\alpha_s]} =A_{[\alpha_{t,s}\star\alpha_s]}=A_{[\alpha_t]}\\
		&=A(t,0).
	\end{aligned}
	\label{eq:res-update-composition}
\end{equation}

To obtain an evolution equation from this composition law, first consider an environment held fixed at \(\lambda\) for duration \(\tau\), and write \(A_\lambda(\tau)\) for the corresponding response update. Concatenating two such procedures simply holds the same configuration fixed for their combined duration. Hence
\begin{equation}
	A_\lambda(\tau+\sigma)
	=A_\lambda(\tau)A_\lambda(\sigma),
	\qquad
	A_\lambda(0)=I_V.
\end{equation}
Assuming that the response update \(A_\lambda(\tau)\) varies continuously with the duration \(\tau\), this finite-dimensional composition law implies that the updates have the exponential form
\begin{equation}
	A_\lambda(\tau)=e^{\tau L(\lambda)},\qquad \tau\ge0.
\end{equation}
Here \(L(\lambda)\) is the right derivative at zero duration.

We now return to the continuously varying configuration \(\lambda(t)\) and examine the short-interval update \(A(t+\Delta t,t)\). Eq.~\eqref{eq:res-update-composition} gives the exact relation
\begin{equation}
	A(t+\Delta t,0)=A(t+\Delta t,t)A(t,0).
\end{equation}

We derive the evolution equation first under the assumption that the short-interval update \(A(t+\Delta t,t)\) is differentiable from the right at \(\Delta t=0\), and that its derivative agrees with the generator \(L(\lambda(t))\) for the environment held fixed at its instantaneous configuration. Later we will derive both of these properties from continuity assumptions on the contextual probabilities.

Since \(A(t,t)=I_V\), we obtain the first-order expansion
\begin{equation}
A(t+\Delta t,t)
=
I_V+\Delta t\,L(\lambda(t))+o(\Delta t).
\end{equation}
Substituting into the concatenation relation gives
\begin{equation}
\frac{A(t+\Delta t,0)-A(t,0)}{\Delta t}
=
L(\lambda(t))A(t,0)+o(1).
\end{equation}
Taking \(\Delta t\downarrow0\), we obtain
\begin{equation}
	\frac{\partial}{\partial t}A(t,0)
	=
	L(\lambda(t))A(t,0).
\end{equation}

Consequently, an initial response \(x_0\) evolves as \(x(t)=A(t,0)x_0\), satisfying
\begin{equation}
	\dot x(t)=L(\lambda(t))x(t).
\end{equation}

Theorem~\ref{thm:response-dynamics} in Appendix~\ref{app:response-time} derives the exponential updates, the first-order expansion, and the resulting evolution equations from procedure composition, finite response dimension, and continuity assumptions on the contextual probabilities. Differentiability of the response updates need not be assumed separately, and the environmental trajectory \(\lambda(t)\) need only be continuous.

Although the response at time \(t\) depends in general on the entire preceding environmental trajectory, its evolution is governed by a time-local equation whose generator depends only on the instantaneous environmental setting. The predictively relevant information about the preceding history is retained in the response itself. A time-local evolution equation for the complete predictive response is compatible with non-Markovian dynamics of the system's configurations and need not imply a closed Markov equation for the configuration probabilities alone.

The assumption of a finite-dimensional response space plays a crucial role in the continuous-time derivation. Although a response may contain infinitely many predictions, we have assumed that finitely many real coefficients determine them all. Together with procedure composition and the continuity assumptions on the contextual probabilities, this finite-dimensional structure yields differentiable response evolution along continuously varying environmental trajectories. The applicability of these assumptions to a given system requires empirical justification. As shown in the reversible case below, finite response dimension follows from the compatible quantum representation, which gives \(\dim V\le N^2\).

\section{A compatible quantum encoding}
\label{sec:quantum-lift}

For this section and Section~\ref{sec:von-neumann}, suppose that every class in the procedure family has an operational inverse. Write \(G=M\) for its procedure group. Histories and continuations both range over \(G\).

Suppose each rooted kernel is \textbf{unistochastic}: its entries are the squared moduli of a unitary matrix. This supplies a unitary lift for each kernel separately.

We further require that these lifts can be chosen jointly:
\begin{equation}
\Gamma_g(j\mid i)=|(U_g)_{ji}|^2,\qquad
U_{hg}=e^{i\theta(h,g)}U_hU_g.
\label{eq:comp-proj-unit-rep}
\end{equation}
This is a \textbf{compatible projective unitary representation} of the procedure group. We normalize \(U_e=I_N\).

The substantive quantum assumption is that such a choice of lifts exists. Appendix~\ref{app:examples} exhibits a reversible procedure family for which every rooted kernel is unistochastic, yet no choice of lifts satisfies the projective composition law in Eq.~\eqref{eq:comp-proj-unit-rep}.

Even when a compatible projective unitary representation of \(G\) exists, the same rooted kernels can admit infinitely many other choices of unitary lifts that violate the projective composition law.\footnote{Let \(U_g\) be a compatible choice and put \(V_g=U_gD_g\), where each \(D_g\) is diagonal and unitary. Right multiplication by \(D_g\) changes only column phases, so \([V_g]_\odot=\Gamma_g\) for every procedure class, including every composite class. In the product \(V_hV_g=U_hD_hU_gD_g\), the diagonal unitary \(D_h\) acts between \(U_h\) and \(U_g\). Thus \(V_hV_g\) can differ from \(V_{hg}\) by more than a global phase.}

In Appendix~\ref{app:comm-proj-rep} we show that, when at least one rooted kernel has a strictly positive column, a choice of lifts satisfying Eq.~\eqref{eq:comp-proj-unit-rep} exists if and only if the individual unitary lifts \(V_g\) can be chosen so that each future procedure \(h\) admits a common CPTP update \(\mathcal F_h\) for all initial configurations \(i\) and preceding procedures \(g\). In other words, under this condition, the unitary lifts can be chosen to form a projective unitary representation of the procedure group precisely when each procedure can be assigned a single quantum channel that updates the current lifted state, however that state was prepared.

Writing \(P^i=|i\rangle\langle i|\), assign
\begin{equation}
\rho_i(g)=U_gP^iU_g^\dagger.
\end{equation}
For an initial distribution \(p\), use
\begin{equation}
\rho_p(g)=\sum_i p_i\rho_i(g).
\end{equation}
These states reproduce the system configuration probabilities and have the common update
\begin{equation}
\rho_p(hg)=U_h\rho_p(g)U_h^\dagger.
\end{equation}
They also reproduce every continuation prediction:
\begin{equation}
	[\Gamma_{rg}p]_j
	=\operatorname{Tr}\!\left(E_r^j\rho_p(g)\right),
	\qquad E_r^j=U_r^\dagger P^jU_r.
\end{equation}
This is the stochastic--quantum dictionary~\cite{Barandes2025} applied to the composite procedure \(rg\), with the action of the continuation \(r\) absorbed into the readout projector \(E_r^j\). The density matrix \(\rho_p(g)\) is therefore a sufficient predictive state for the specified procedure and readout family.

Moreover, the full responses and their assigned density matrices have exactly the same linear relations. If \(S\) is the real span of the realized density matrices, there is a fixed linear isomorphism
\begin{equation}
	B:V\longrightarrow S,\qquad Bx_{i,g}=\rho_i(g).
\end{equation}
Thus, the response function and its density-matrix representation contain exactly the same predictive information. Furthermore, the isomorphism carries each linear response update into the corresponding unitary conjugation:
\begin{equation}
	B(A_hx)=U_h(Bx)U_h^\dagger,\qquad x\in V.
\end{equation}
Theorem~\ref{thm:quantum-encoding} in Appendix~\ref{app:quantum} proves these claims. Its proof uses the inverse continuation \(r^{-1}\) to identify the readout effect \(E_r^j\) with the prepared state \(\rho_j(r^{-1})\).

In this unitary specialization, we have \(\dim V=\dim S\le N^2\). Finite response dimension therefore follows from the compatible quantum representation and need not be assumed independently.

\section{Hamiltonian evolution}
\label{sec:von-neumann}

For a physical response \(x\), write \(\rho=Bx\). When the environment is held fixed at \(\lambda\) for duration \(\tau\), write \(U_\lambda(\tau)\) for a unitary implementing the action of this procedure on the realized states. Compatibility of the quantum encoding gives
\begin{equation}
BA_\lambda(\tau)x
=
U_\lambda(\tau)\rho\,U_\lambda(\tau)^\dagger.
\end{equation}
Under the probability continuity assumptions of Section~\ref{subsec:continuity-assumptions}, the response update has generator \(L(\lambda)\) by Theorem~\ref{thm:response-dynamics}. Since \(B\) is fixed and linear, differentiating at \(\tau=0^+\) gives
\begin{equation}
BL(\lambda)x
=
\left.\frac{d}{d\tau}
\bigl(U_\lambda(\tau)\rho\,U_\lambda(\tau)^\dagger\bigr)
\right|_{\tau=0^+}.
\end{equation}

To illustrate how the commutator form of the generator arises, consider a differentiable choice of implementing unitaries, normalized by \(U_\lambda(0)=I_N\).\footnote{Differentiability is used here to simplify the derivation, but need not be imposed as an additional assumption, as established in Appendix~\ref{app:quantum}.}

Differentiating the unitarity relation \(U_\lambda(\tau)^\dagger U_\lambda(\tau)=I\) at zero gives
\begin{equation}
U_\lambda'(0)^\dagger=-U_\lambda'(0).
\end{equation}
Consequently, the matrix
\begin{equation}
H(\lambda):=i\hbar\,U_\lambda'(0)
\end{equation}
is Hermitian. The product rule now yields
\begin{equation}
\begin{aligned}
	BL(\lambda)x
	&=
	U_\lambda'(0)\rho+\rho\,U_\lambda'(0)^\dagger\\
	&=
	-\frac{i}{\hbar}[H(\lambda),\rho].
\end{aligned}
\end{equation}
Since the response update is common to all preceding procedure histories, the Hamiltonian \(H(\lambda)\) depends only on the environmental setting \(\lambda\), not on the history that produced the current response.

For a continuously varying environmental configuration, the response satisfies \(\dot x(t)=L(\lambda(t))x(t)\). Its density matrix \(\rho(t)=Bx(t)\) therefore satisfies
\begin{equation}
\dot\rho(t)
=
B\dot x(t)
=
BL(\lambda(t))x(t).
\end{equation}
Applying the generator identity gives
\begin{equation}
	i\hbar\,\dot\rho(t)
	=
	[H(\lambda(t)),\rho(t)].
\end{equation}
This is the von Neumann equation for the predictive density matrix.

Theorem~\ref{thm:hamiltonian-generator} in Appendix~\ref{app:quantum} establishes the commutator form of the generator without differentiating the individual unitary matrices. It further establishes the existence of a differentiable unitary implementation and a continuous choice of \(H(\lambda)\). Under the compatible projective unitary representation already assumed, the logical progression is
\begin{equation*}
	\begin{gathered}
		\text{Continuity of contextual stochastic probabilities}\\
		\Downarrow\\
		\text{Continuity of the response action}\\
		\Downarrow\\
		\text{Continuity of the unitary-conjugation action}\\
		\Downarrow\\
		\text{Existence of a continuously varying derivation generator}\\
		\Downarrow\\
		\text{Existence of a continuously varying Hamiltonian}\\
		\Downarrow\\
		\text{von Neumann evolution}.
	\end{gathered}
\end{equation*}
Thus, the regularity required for Hamiltonian evolution is inherited from the stochastic description, without imposing continuity or differentiability on the originally chosen unitary representatives \(U_g\).

\section{Discussion}

An environmental trajectory prescribes the control applied in an experiment. Specifying that control leaves open how the system will respond. A central aim of physical modelling is to characterize this response by a law that applies across the range of conditions an experimenter can prescribe. In the present framework, the assignment \(\alpha\mapsto\Gamma_\alpha\) specifies such a predictive law. To give the rooted kernel for every admissible procedure is to specify, for each initial configuration, the probabilities of the possible final configurations in every such experiment.

Fix a complete environmental trajectory \(\bar\lambda:[0,T]\to\Lambda\), and let \(g_t=[\bar\lambda|_{[0,t)}]\) denote the class of its prefix at time \(t\). The prefix kernels give the time-indexed family \(\Gamma(t\leftarrow 0)=\Gamma_{g_t}\), with \(p(t)=\Gamma(t\leftarrow 0)p(0)\) for every initial distribution \(p(0)\). The full response law also specifies \(\Gamma_{rg_t}\) for every alternative continuation \(r\) of that prefix. To obtain stochastic data of the form considered in the original stochastic--quantum correspondence~\cite{Barandes2025}, we retain only the rooted family of kernels $\{\Gamma(t\leftarrow 0)\}_t$, setting aside the additional constraints supplied by those alternative continuations.

Given this time-indexed unistochastic family, Barandes assumes a differentiable unitary lift \(U(t)\) and derives the von Neumann equation with Hamiltonian \(H_U(t)=i\hbar\,\dot U(t)U(t)^\dagger\). Different differentiable lifts can reproduce every retained configuration probability and yield different Hamiltonians and intermediate density matrices. Such lifts are operationally indistinguishable with respect to the readouts along the prescribed trajectory. In particular, if the rooted families for two protocols are lifted independently, the lifts can assign different density matrices to a preparation shared by both protocols.

For a fixed preparation, the context-dependent family gives the configuration probabilities for every alternative continuation, in addition to those encoded in the rooted kernels along the prescribed trajectory. For an initial configuration \(i\) and a preceding procedure class \(g\), the kernels of the composite procedures give \(x_{i,g}(r,j)=\Gamma_{rg}(j\mid i)\) for every continuation \(r\) and final readout \(j\). These probabilities fully specify the preparation's predictive response. Within a fixed compatible quantum encoding, this response uniquely determines the density matrix assigned to the preparation, whichever continuation is chosen in the experiment.

Under the assumptions of Theorem~\ref{thm:hamiltonian-generator}, the predictive law for the system admits two equivalent descriptions. One can specify the full family of contextual stochastic kernels, or one can give a single Hamiltonian assignment \(\lambda\mapsto H(\lambda)\) in the lifted description. The economy of the Hamiltonian description comes from specifying the generator once for each instantaneous setting. The same generator applies whenever that setting occurs, and integrating the von Neumann equation gives the configuration probabilities for each complete procedure. This economy helps explain the familiar role of the Hamiltonian in physics as a means of specifying a system's dynamical law.

\section{Conclusion}

We have defined experimental procedures as environmental trajectories over finite time intervals and assigned a system endpoint kernel to each procedure. By identifying procedures that are indistinguishable in all experimental contexts, we obtain a monoid of procedure classes whose identity is the class of the neutral procedure. If every class admits an inverse, this monoid is a group.

We have also introduced the response function as a predictive description of the state of a generally non-Markovian stochastic system. By collecting the probabilities associated with all possible continuations, the response function retains the predictive information that may be absent from the instantaneous configuration distribution. The composition of procedures naturally induces a common linear update on these responses. Already for a procedure monoid, continuity of the contextual probabilities yields a continuous-time evolution equation on the finite-dimensional response space.

Under a compatible projective unitary representation of the procedure group, the response functions admit a faithful density-matrix encoding, with their updates represented by unitary conjugation. Continuity conditions imposed directly on the contextual stochastic probabilities then yield the von Neumann equation with a Hamiltonian that can be chosen as a continuous function of the instantaneous environmental setting.

For this reversible family, the assumption that yields the quantum encoding is joint compatibility with a projective unitary representation of the procedure group. 

Describing experimental procedures through their contextual stochastic probabilities gives a stochastic interpretation of quantum dynamics. In a compatible quantum realization, a single density matrix encodes the readout probabilities for every possible continuation of a preparation, and the von Neumann equation describes how those predictions change along a continuous environmental trajectory. This construction lends further support to the hypothesis that quantum mechanics is fundamentally stochastic in origin.

\section*{AI Use Disclosure}

The proofs presented in the appendices for Lemmas~\ref{lem:response-norm} and~\ref{lem:finite-evaluations}, Theorems~\ref{thm:response-dynamics}, \ref{thm:hamiltonian-generator} and \ref{thm:common-update-proj-unit-rep}, and Lemma~\ref{lem:inner-derivation} were written by the AI tool ChatGPT (OpenAI) under the direction of the author. The author has read, reviewed, and understood these proofs and takes full responsibility for the content of the manuscript, including any errors or omissions.

\appendix
\section{The operational procedure monoid}
\label{app:operational}
\begin{proposition}[The operational procedure monoid and its reversible classes]
	\label{prop:operational-monoid}
	With the definitions of Section~\ref{sec:procedures}, the procedure classes \(M=\mathcal P/{\sim}\) form a monoid under the well-defined product
	\begin{equation}
		[\beta][\alpha]=[\beta\star\alpha],
	\end{equation}
	with identity \(e=[\varnothing]\). Every neutral procedure \(\varepsilon\) belongs to the identity class \(e\).
	
	The rooted kernels are assigned to these classes by
	\begin{equation}
		\Gamma_a:=\Gamma_\alpha,\qquad a=[\alpha]\in M.
	\end{equation}
	This assignment is independent of the chosen representative \(\alpha\), and \(\Gamma_e=\Gamma_\varnothing=I_N\).
	
	If every procedure admits an operational inverse, the monoid is a group with \([\alpha]^{-1}=[\alpha^{-1}]\).
\end{proposition}	
\begin{proof}
Let \(\alpha,\beta,\gamma\in\mathcal P\). Compare
\begin{equation}
(\gamma\star\beta)\star\alpha
\qquad\text{and}\qquad
\gamma\star(\beta\star\alpha).
\end{equation}
The first performs \(\alpha\), followed by the composite “\(\beta\) then \(\gamma\).” The second performs the composite “\(\alpha\) then \(\beta\),” followed by \(\gamma\). Both have domain \([0,T)\), where \( T=\tau_\alpha+\tau_\beta+\tau_\gamma. \) At each elapsed time \(t\), both functions take the value
\begin{equation}
\begin{cases}
\alpha(t),&0\le t<\tau_\alpha,\\[1mm]
\beta(t-\tau_\alpha),
&\tau_\alpha\le t<\tau_\alpha+\tau_\beta,\\[1mm]
\gamma(t-\tau_\alpha-\tau_\beta),
&\tau_\alpha+\tau_\beta\le t<T.
\end{cases}
\end{equation}
Their domains and values agree, so concatenation of procedures is associative:
\begin{equation}
(\gamma\star\beta)\star\alpha
=\gamma\star(\beta\star\alpha).
\end{equation}

Next, recall the definition of operational equivalence:
\begin{equation}
\alpha\sim\beta
\quad\Longleftrightarrow\quad
\Gamma_{\zeta\star\alpha\star\gamma}
=\Gamma_{\zeta\star\beta\star\gamma}
\quad\text{for every }\gamma,\zeta.
\end{equation}
Reflexivity follows because each kernel equals itself. Symmetry follows by reversing an equality, and transitivity follows by chaining equalities in each fixed context. Therefore \(\sim\) is an equivalence relation on the procedure family \(\mathcal P\).

We must also show that equivalence survives concatenation with another procedure. Suppose \(\alpha\sim\beta\), and let \(\kappa\in\mathcal P\). We want to prove \(\kappa\star\alpha\sim\kappa\star\beta\) and \(\alpha\star\kappa\sim\beta\star\kappa\). First append \(\kappa\) after either procedure. For arbitrary preceding and subsequent procedures \(\gamma,\zeta\),
\begin{equation}
\begin{aligned}
\Gamma_{\zeta\star(\kappa\star\alpha)\star\gamma}
&=\Gamma_{(\zeta\star\kappa)\star\alpha\star\gamma}\\
&=\Gamma_{(\zeta\star\kappa)\star\beta\star\gamma}\\
&=\Gamma_{\zeta\star(\kappa\star\beta)\star\gamma},
\end{aligned}
\end{equation}
where the middle equality follows from \(\alpha\sim\beta\). Since \(\gamma,\zeta\) are arbitrary, this proves \(\kappa\star\alpha\sim\kappa\star\beta\). Similarly, placing \(\kappa\) before either procedure and applying the same argument gives \(\alpha\star\kappa\sim\beta\star\kappa\). Composition of equivalence classes is consequently well-defined and associative. 

For every \(a=[\alpha]\in M\),
\begin{equation}
		ea
		=[\varnothing][\alpha]
		=[\varnothing\star\alpha]
		=[\alpha]=a.
\end{equation}
Similarly, $ae = a$. Hence \(e\) is a two-sided identity. Together with the well-defined associative product established above, this proves that \(M\) is a monoid with identity \(e=[\varnothing]\). 

To verify that \(\Gamma_a\) is independent of its representative, let \(a=[\alpha]=[\beta]\). Then \(\alpha\sim\beta\), so taking both surrounding procedures to be empty gives \( \Gamma_\alpha =\Gamma_{\varnothing\star\alpha\star\varnothing} =\Gamma_{\varnothing\star\beta\star\varnothing} =\Gamma_\beta. \) Hence every representative of \(a\) gives the same matrix \(\Gamma_a\). The assigned kernel of the empty procedure gives \(\Gamma_e=\Gamma_\varnothing=I_N\).

A procedure \(\varepsilon\) is neutral if and only if, for every \(\gamma,\zeta\),
\begin{equation}
	\Gamma_{\zeta\star\varepsilon\star\gamma}
	=\Gamma_{\zeta\star\gamma}
	=\Gamma_{\zeta\star\varnothing\star\gamma}.
\end{equation}
Thus \([\varepsilon]=[\varnothing]=e\). 

If every procedure \(\alpha\) admits an operational inverse \(\alpha^{-1}\), the defining relations give
\begin{equation}
[\alpha^{-1}][\alpha]=[\alpha][\alpha^{-1}]=e.
\end{equation}
Thus \(M\) is a group with \([\alpha]^{-1}=[\alpha^{-1}]\).
\end{proof}

\section{The common response action}
\label{app:response-action}

\begin{proposition}[The linear response representation]
\label{prop:response-action}
For \(g,r\in M\), define
\begin{equation}
x_{i,g}(r,j)=\Gamma_{rg}(j\mid i),\qquad
V=\operatorname{span}_{\mathbb R}\{x_{i,g}:i,g\}.
\end{equation}
For each \(h\in M\) and \(x\in V\), define \(A_hx\) pointwise by
\begin{equation}
(A_hx)(r,j):=x(rh,j).
\end{equation}
Then \(A_hx\in V\). The resulting maps \(A_h:V\to V\) are linear and satisfy
\begin{equation}
A_hA_g=A_{hg},\qquad A_e=I_V.
\end{equation}
Thus the assignment \(h\mapsto A_h\) defines a linear representation of \(M\) on \(V\).
\end{proposition}

\begin{proof}
For \(x,y\in V\) and real coefficients \(c_1,c_2\), the defining rule gives
\begin{equation}
\begin{aligned}
\bigl(A_h(c_1x+c_2y)\bigr)(r,j)
&=(c_1x+c_2y)(rh,j)\\
&=c_1x(rh,j)+c_2y(rh,j)\\
&=c_1(A_hx)(r,j)+c_2(A_hy)(r,j).
\end{aligned}
\end{equation}
Since this holds for every \(r,j\), \(A_h(c_1x+c_2y)=c_1A_hx+c_2A_hy\), proving linearity. 

Since \(A_h\) sends each prepared response \(x_{i,g}\) to the prepared response \(x_{i,hg}\), linearity implies that it maps their span \(V\) into itself.

For any \(x\in V\),
\begin{equation}
(A_hA_gx)(r,j)=x(rhg,j)=(A_{hg}x)(r,j).
\end{equation}
Also, \((A_ex)(r,j)=x(re,j)=x(r,j)\), so \(A_e=I_V\).
\end{proof}

The representation above is constructed directly from the stochastic responses and is valid in any response dimension.

\section{Continuous-time response evolution}
\label{app:response-time}

We seek a differential equation for the full predictive response when the environmental configuration varies continuously in time. We use the response action of Appendix~\ref{app:response-action} and impose assumptions on how contextual system probabilities vary with the environmental control. For finite-dimensional \(V\), these assumptions lead to the evolution equation proved in Theorem~\ref{thm:response-dynamics}.

\subsection{Continuity assumptions}
\label{subsec:continuity-assumptions}

Equip \(\Lambda\) with a metric \(d\).

For every \(T>0\) and every continuous environmental trajectory \(\lambda:[0,T]\to\Lambda\), we assume that its restriction to \([0,T)\) belongs to the procedure family \(\mathcal P\). Closure under concatenation then includes the piecewise-constant approximations used below.

We impose the following two continuity conditions on the system probabilities for every choice of preceding and subsequent procedures \(\gamma,\zeta\), initial configuration \(i\), and final readout \(j\). These choices are held fixed while the inserted procedure is varied.
\Needspace{10\baselineskip}
\begin{enumerate}
\item \textbf{(C1) Constant environmental configurations.} Let \(\alpha\) hold the environment fixed at \(\lambda\) for duration \(\tau\). We require
\begin{equation}
\Gamma_{\zeta\star\alpha\star\gamma}(j\mid i)
\end{equation}
to depend jointly continuously on \((\lambda,\tau)\), including its extension to \(\tau=0\), where the insertion is omitted:
\begin{equation}
\Gamma_{\zeta\star\alpha\star\gamma}(j\mid i)
\longrightarrow
\Gamma_{\zeta\star\gamma}(j\mid i)
\qquad(\tau\downarrow0).
\end{equation}
The limiting probability is the one obtained when the insertion is omitted.

\item \textbf{(C2) Approximation of an environmental trajectory.} Fix a continuous procedure \(\alpha\) of duration \(T\). For every \(\epsilon>0\), there is an \(\eta>0\) such that every procedure \(\beta\) of the same duration satisfies
\begin{equation}
\begin{gathered}
\sup_{0\le s<T}d\bigl(\beta(s),\alpha(s)\bigr)<\eta\\
\Longrightarrow\quad
\bigl|\Gamma_{\zeta\star\beta\star\gamma}(j\mid i)
-\Gamma_{\zeta\star\alpha\star\gamma}(j\mid i)\bigr|<\epsilon .
\end{gathered}
\end{equation}
\end{enumerate}

These are conditions on the controlled stochastic family. They are stronger than continuity of an isolated rooted kernel: other preceding and subsequent procedures may reveal a discontinuity that this kernel alone does not detect.

\subsection{Continuity of the response updates}
\label{subsec:response-continuity}

For two physical responses \(x,y\), the quantity \(\sup_{r,j}|x(r,j)-y(r,j)|\) measures the largest discrepancy in a predicted single-outcome probability, over all continuations. The following lemma shows that this discrepancy cannot increase under a common update. We use the resulting norm in Lemma~\ref{lem:finite-evaluations} to formulate operator continuity and in Theorem~\ref{thm:response-dynamics} to control the approximation of continuous environmental trajectories.

\begin{lemma}[Contraction of the response norm]
\label{lem:response-norm}
Every \(x\in V\) is bounded, and
\begin{equation}
\|x\|_\infty:=\sup_{r,j}|x(r,j)|
\end{equation}
defines a norm on \(V\). For every \(h\in M\),
\begin{equation}
\|A_hx\|_\infty\le\|x\|_\infty.
\end{equation}
Equality holds for every \(x\) if \(h\) has an operational inverse.
\end{lemma}

\begin{proof}
Since \(V\) is the real span of the response functions, every \(x\in V\) is a finite real linear combination of them. Each generating response lies between zero and one. A finite linear combination \(x=\sum_\ell c_\ell x_{i_\ell,g_\ell}\) therefore satisfies \(\sup_{r,j}|x(r,j)|\le\sum_\ell|c_\ell|\). Thus \(\|x\|_\infty<\infty\) for every \(x\in V\), and the usual properties of the supremum show that \(\|\cdot\|_\infty\) defines a norm on \(V\). Every \(rh\) is an available continuation in \(M\). Hence
\begin{equation}
\|A_hx\|_\infty=\sup_{r\in M,j}|x(rh,j)|
\le\sup_{q\in M,j}|x(q,j)|=\|x\|_\infty.
\end{equation}
If \(h\) has an inverse in \(M\), every \(q\in M\) occurs as \(q=(qh^{-1})h\), giving equality.
\end{proof}

For bounded real linear maps \(T:V\to V\), we use the operator norm induced by the response norm of Lemma~\ref{lem:response-norm}:
\begin{equation}
\|T\|:=\sup_{x\ne0}\frac{\|Tx\|_\infty}{\|x\|_\infty},
\qquad T:V\to V.
\end{equation}

The continuity assumptions concern individual experimental probabilities. The next lemma shows that, in finite response dimension, they imply continuity of the entire response-update operator in operator norm. 

\begin{lemma}[Pointwise probability continuity controls finite response spaces]
\label{lem:finite-evaluations} 
Suppose \(\dim V=D<\infty\). Each probability-continuity condition separately implies its corresponding operator-norm continuity:
\begin{enumerate}
\item Under (C1), the response update for a constant environmental configuration depends jointly continuously on the configuration and duration, including the extension to the identity update at duration zero.
\item Under (C2), uniform approximation of a continuous environmental trajectory by procedures of the same duration gives convergence of their response updates in operator norm.
\end{enumerate}
\end{lemma}

\begin{proof}
	Choose a basis \((v_k)_{k=1}^D\) from the generating responses, with \(v_k=x_{i_k,g_k}\). Evaluating \(x=\sum_{k=1}^D c_kv_k\) at a continuation \(z\) and readout \(j\) gives the linear equation
	\begin{equation}
	x(z,j)=v_1(z,j)c_1+v_2(z,j)c_2+\cdots+v_D(z,j)c_D.
	\end{equation}
	The coefficient vector of this equation is \(\bigl(v_1(z,j),\ldots,v_D(z,j)\bigr)\).
	
	Taken over all pairs \((z,j)\), these coefficient vectors span \(\mathbb R^D\). Indeed, if their span were a proper subspace, there would be a nonzero vector \(c=(c_1,\ldots,c_D)\) orthogonal to every coefficient vector. This would give
	\begin{equation}
	\sum_{k=1}^D c_kv_k(z,j)=0
	\qquad\text{for every }(z,j).
	\end{equation}
	Thus \(x=0\). Linear independence of the \(v_k\) then forces \(c=0\), contradicting the choice of \(c\ne0\).
	
	We can therefore choose and fix \(D\) pairs \((z_\ell,j_\ell)\) whose coefficient vectors are linearly independent. Stacking these vectors as rows gives the invertible evaluation matrix \(E\), with entries \(E_{\ell m}=v_m(z_\ell,j_\ell)\).
	
	For an inserted procedure of class \(a\in M\), the selected evaluations of \(A_av_k\) are
	\begin{equation}
		(A_av_k)(z_\ell,j_\ell)
		=v_k(z_\ell a,j_\ell)
		=\Gamma_{z_\ell a g_k}(j_\ell\mid i_k).
	\end{equation}
	Here \(\Gamma_{z_\ell a g_k}\) denotes the system kernel of any representative of the composite class \(z_\ell a g_k\).
	
	For each \(k\), applying \(E^{-1}\) to the column vector of these \(D\) evaluations gives the coefficients of \(A_av_k\) in the chosen basis. These coefficients form column \(k\) of the update matrix \([A_a]_{(v_k)}\). Since \(E^{-1}\) is fixed, each entry of the update matrix is a fixed linear combination of the selected contextual probabilities. Convergence of those probabilities therefore gives entrywise convergence of the update matrices.
	
	The chosen basis defines a linear isomorphism
	\begin{equation}
	\Phi:\mathbb R^{D^2}\longrightarrow \operatorname{End}_{\mathbb R}(V),
	\qquad [A]_{(v_k)}\longmapsto A,
	\end{equation}
	where a matrix is identified with its \(D^2\) entries. Equip \(\mathbb R^{D^2}\) with its usual Euclidean topology and \(\operatorname{End}_{\mathbb R}(V)\) with the topology induced by the operator norm. The real-scalar form of Rudin's theorem \cite[Theorem~1.21(a)]{Rudin1991} says that \(\Phi\) is a homeomorphism. Entrywise convergence of the update matrices is convergence in the domain of \(\Phi\), so continuity of \(\Phi\) gives operator-norm convergence of the corresponding updates. Continuity of \(\Phi^{-1}\) gives the converse.
	
	To apply (C1) and (C2) to the selected contextual probabilities, take fixed representatives of \(g_k\) and \(z_\ell\) as the preceding and subsequent procedures, respectively, and let \(a\) denote the class of the varying inserted procedure.
	
Under (C1), the selected probabilities vary jointly continuously with the constant configuration and duration, so the response update does too in operator norm. At duration zero the insertion is omitted, giving the identity update \(I_V\). This proves part~1.
	
	Under (C2), uniform approximation of the trajectory at fixed duration gives convergence of each selected probability to its value for the target trajectory. The corresponding response updates therefore converge in operator norm, proving part~2.
\end{proof}

The two conditions have separate roles in Theorem~\ref{thm:response-dynamics}: the conclusion from (C1) is used to construct the generators for constant environmental configurations, while the conclusion from (C2) identifies the limits of stepwise approximations with the prescribed continuous procedures.

Finite-dimensionality is assumed here. For a system with \(N\) configurations, it follows from a compatible quantum representation, which gives \(\dim V\le N^2\) (Appendix~\ref{app:quantum}).

\subsection{The response evolution theorem}
\label{subsec:response-evolution}

Let \(\alpha_{\lambda,\tau}\) be the procedure that holds the environment fixed at \(\lambda\) for duration \(\tau>0\), and let \(a_{\lambda,\tau}=[\alpha_{\lambda,\tau}]\) be its class in \(M\). Write
\begin{equation}
	A_\lambda(\tau):=A_{a_{\lambda,\tau}}
\end{equation}
for this family of response updates. At \(\tau=0\), use \(A_\lambda(0)=I_V\).

\Needspace{10\baselineskip}
\begin{theorem}[Response evolution from operational continuity]
	\label{thm:response-dynamics}
	Retain the procedure monoid and system kernels of Appendix~\ref{app:operational}, and the response action of Proposition~\ref{prop:response-action}. Assume the conditions (C1)--(C2) of Section~\ref{subsec:continuity-assumptions}, and suppose \(\dim V<\infty\).
	
	There is a continuous assignment of real linear operators
	\begin{equation}
		\lambda\longmapsto L(\lambda)\in\operatorname{End}_{\mathbb R}(V)
	\end{equation}
	such that
	\begin{equation}
		A_\lambda(\tau)=e^{\tau L(\lambda)},\qquad
		L(\lambda)=\left.\frac{d}{d\tau}A_\lambda(\tau)\right|_{\tau=0^+}.
	\end{equation}
	For a continuous environmental trajectory \(\lambda:[0,T]\to\Lambda\), write
	\begin{equation}
		\alpha_t=\lambda|_{[0,t)},\qquad 0\le t\le T,
	\end{equation}
	for its prefix procedure at time \(t\), with \(\alpha_0=\varnothing\). Put \(a_t=[\alpha_t]\) and write \(A(t,0):=A_{a_t}\) for the response update assigned to this prefix. Then
	\begin{equation}
		\frac{\partial}{\partial t}A(t,0)
		=L(\lambda(t))A(t,0).
	\end{equation}
	Every initial response \(x_0\in V\) therefore evolves by
	\begin{equation}
		x(t)=A(t,0)x_0,\qquad \dot x(t)=L(\lambda(t))x(t).
	\end{equation}
	These evolutions are continuously differentiable, with one-sided derivatives at the endpoints. In particular, differentiability of the environmental trajectory or of the response updates is not separately assumed.
\end{theorem}

\begin{proof}
	\proofstep{1. Derive the generators for constant environmental configurations.}
	
	First fix \(\lambda\). We show that \(A_\lambda(\tau)\) has a right derivative at zero duration, which defines the generator \(L(\lambda)\).
	
	Concatenation of constant procedures gives
	\begin{equation}
		A_\lambda(\tau+\sigma)=A_\lambda(\tau)A_\lambda(\sigma),
		\qquad \tau,\sigma\ge0.
	\end{equation}
	By Lemma~\ref{lem:finite-evaluations}, \(A_\lambda(\tau)\) is jointly continuous in \((\lambda,\tau)\), including at \(\tau=0\), where \(A_\lambda(0)=I_V\).
	
	Averaging the updates over a short interval lets us use this continuity to compute the derivative. Define
	\begin{equation}
		R_\lambda:=\int_0^{\tau_0} A_\lambda(s)\,ds.
	\end{equation}
	The average \(\tau_0^{-1}R_\lambda\) tends to \(I_V\) as \(\tau_0\downarrow0\), so we choose \(\tau_0>0\) small enough that \(R_\lambda\) is invertible.
	
	Multiplying \(R_\lambda\) on the left by \(A_\lambda(u)\) shifts the integration interval by \(u\), since \(A_\lambda(u)A_\lambda(s)=A_\lambda(u+s)\). For \(0<u<\tau_0\), subtracting the original integral cancels the overlap and leaves two intervals of length \(u\):
	\begin{equation}
		\begin{aligned}
			(A_\lambda(u)-I_V)R_\lambda
			&=\int_0^{\tau_0}
			\bigl(A_\lambda(u+s)-A_\lambda(s)\bigr)\,ds\\
			&=\int_u^{\tau_0+u} A_\lambda(s)\,ds
			-\int_0^{\tau_0} A_\lambda(s)\,ds\\
			&=\int_{\tau_0}^{\tau_0+u} A_\lambda(s)\,ds
			-\int_0^u A_\lambda(s)\,ds.
		\end{aligned}
	\end{equation}
	Dividing by \(u\) turns the two remaining integrals into averages near \(\tau_0\) and \(0\). By continuity, as \(u\downarrow0\),
	\begin{equation}
		\frac{1}{u}\int_{\tau_0}^{\tau_0+u} A_\lambda(s)\,ds
		\longrightarrow A_\lambda(\tau_0),
		\qquad
		\frac{1}{u}\int_0^u A_\lambda(s)\,ds
		\longrightarrow A_\lambda(0)=I_V.
	\end{equation}
	Multiplying on the right by the fixed inverse \(R_\lambda^{-1}\) then gives the right derivative at zero and hence the generator
	\begin{equation}
		L(\lambda)
		=\lim_{u\downarrow0}\frac{A_\lambda(u)-I_V}{u}
		=\bigl(A_\lambda(\tau_0)-I_V\bigr)R_\lambda^{-1}.
	\end{equation}
	
	The derivative at zero determines the rate of change at every duration \(\tau\). Appending a short segment of duration \(u\) applies \(A_\lambda(u)\) to the update already accumulated over \(\tau\). Thus, as \(u\downarrow0\),
	\begin{equation}
		\frac{A_\lambda(\tau+u)-A_\lambda(\tau)}{u}
		=
		\frac{A_\lambda(u)-I_V}{u}A_\lambda(\tau)
		\longrightarrow L(\lambda)A_\lambda(\tau).
	\end{equation}
	For \(\tau>0\), comparing with the update at duration \(\tau-u\) gives the same limit from the left:
	\begin{equation}
		\frac{A_\lambda(\tau)-A_\lambda(\tau-u)}{u}
		=
		\frac{A_\lambda(u)-I_V}{u}A_\lambda(\tau-u)
		\longrightarrow L(\lambda)A_\lambda(\tau),
		\qquad 0<u<\tau.
	\end{equation}
	The resulting equation \(\frac{d}{d\tau}A_\lambda(\tau)=L(\lambda)A_\lambda(\tau)\), with initial value \(A_\lambda(0)=I_V\), has solution \(A_\lambda(\tau)=e^{\tau L(\lambda)}\).
	
	We now use the formula for \(L(\lambda)\) to show that the generator varies continuously with the environmental configuration \(\lambda\). Fix a reference configuration \(\lambda_0\) and choose \(\tau_0>0\) for which \(R_{\lambda_0}\) is invertible. Keep this duration fixed in the definition of \(R_\lambda\) as \(\lambda\) approaches \(\lambda_0\). Joint continuity of \(A_\lambda(s)\) and compactness of \([0,\tau_0]\) give uniform convergence \(A_\lambda(s)\to A_{\lambda_0}(s)\) over this interval. Hence \(R_\lambda\to R_{\lambda_0}\).
	
	Nearby \(R_\lambda\) remain invertible, with \(R_\lambda^{-1}\to R_{\lambda_0}^{-1}\). Taking the limit in the generator formula gives
	\begin{equation}
	\lim_{\lambda\to\lambda_0}L(\lambda)
	=
	\bigl(A_{\lambda_0}(\tau_0)-I_V\bigr)R_{\lambda_0}^{-1}
	=
	L(\lambda_0).
	\end{equation}
	Since \(\lambda_0\) was arbitrary, the map \(\lambda\mapsto L(\lambda)\) is continuous. Along a continuous trajectory \(\lambda(t)\), this gives continuity of \(L(\lambda(t))\) and ensures that the stepwise generators used below converge uniformly on a finite time interval as the partition is refined.
	
	\proofstep{2. Construct finite-step response evolutions.}
	
	Put \(L(t):=L(\lambda(t))\). For a partition
	\begin{equation}
		\Pi:\quad0=t_0<t_1<\cdots<t_m=T,\qquad
		\Delta t_k=t_{k+1}-t_k,
	\end{equation}
	hold the environmental configuration fixed at \(\lambda(t_k)\) on \([t_k,t_{k+1})\). Denote the resulting step procedure on \([0,T)\) by \(\alpha_\Pi\). Write \(\alpha_{\Pi,t}:=\alpha_\Pi|_{[0,t)}\) for its prefix at time \(t\) and put
	\begin{equation}
		a_\Pi(t):=[\alpha_{\Pi,t}],\qquad a_\Pi(0)=e.
	\end{equation}
	Set
	\begin{equation}
		L_\Pi(s)=L(t_k)\quad(t_k\le s<t_{k+1}).
	\end{equation}
	Starting with \(A_\Pi(0,0)=I_V\), define
	\begin{equation}
		A_\Pi(t,0)=e^{(t-t_k)L(t_k)}A_\Pi(t_k,0),
		\qquad t_k\le t\le t_{k+1}.
	\end{equation}
	By procedure composition, this is \(A_{a_\Pi(t)}\), the response update for the corresponding prefix of the step procedure. At the final time,
	\begin{equation}
		A_\Pi(T,0)
		=e^{\Delta t_{m-1}L(t_{m-1})}\cdots e^{\Delta t_0L(t_0)}.
	\end{equation}
	Within each interval, \(\partial_tA_\Pi=L_\Pi A_\Pi\). Integrating and summing the intervals gives the exact identity
	\begin{equation}
		A_\Pi(t,0)=I_V+\int_0^t L_\Pi(s)A_\Pi(s,0)\,ds.
		\label{eq:response-step-integral}
	\end{equation}
	
	\proofstep{3. Prove convergence of the finite-step evolutions.}
	
	Since \(L(\lambda)\) varies continuously with \(\lambda\) and the environmental trajectory \(\lambda(t)\) is continuous, \(L(t)=L(\lambda(t))\) is continuous on the compact interval \([0,T]\), and hence uniformly continuous. Uniform continuity on \([0,T]\) gives
	\begin{equation}
		\epsilon_\Pi:=\sup_{0\le s\le T}\|L_\Pi(s)-L(s)\|
		\longrightarrow0
		\quad\text{as }\ |\Pi|:=\max_k\Delta t_k\longrightarrow0,
	\end{equation}
	where we may set \(L_\Pi(T)=L(T)\).
	
	Let \(\Pi'\), given by \(0=t'_0<\cdots<t'_n=T\), be another partition of \([0,T]\). Define its stepwise generator \(L_{\Pi'}\) and response evolution \(A_{\Pi'}\) by the same construction. For \(0\le s\le t\), write \(A_{\Pi'}(t,s)\) for the forward update along the step procedure associated with \(\Pi'\) from \(s\) to \(t\), with \(A_{\Pi'}(t,t)=I_V\). Fix \(t\). Between switching times, varying \(s\) changes the duration of the first constant segment in this product. Differentiating its exponential gives \(\partial_s A_{\Pi'}(t,s)=-A_{\Pi'}(t,s)L_{\Pi'}(s)\). The product rule therefore gives, away from the switching times of either partition,
	\begin{equation}
		\frac{d}{ds}\bigl(A_{\Pi'}(t,s)A_\Pi(s,0)\bigr)
		=A_{\Pi'}(t,s)\bigl(L_\Pi(s)-L_{\Pi'}(s)\bigr)A_\Pi(s,0).
	\end{equation}
	The product is continuous at the switching times. Its values at \(s=0\) and \(s=t\) are \(A_{\Pi'}(t,0)\) and \(A_\Pi(t,0)\), respectively. Integrating and summing over the intervening intervals gives
	\begin{equation}
		A_\Pi(t,0)-A_{\Pi'}(t,0)
		=\int_0^t A_{\Pi'}(t,s)
		\bigl(L_\Pi(s)-L_{\Pi'}(s)\bigr)A_\Pi(s,0)\,ds.
	\end{equation}
	Both response updates in the integrand are contractions by Lemma~\ref{lem:response-norm}. Hence
	\begin{equation}
		\begin{aligned}
			\|A_\Pi(t,0)-A_{\Pi'}(t,0)\|
			&\le\int_0^t \|A_{\Pi'}(t,s)\|\,
			\|L_\Pi(s)-L_{\Pi'}(s)\|\,\|A_\Pi(s,0)\|\,ds\\
			&\le\int_0^t\|L_\Pi(s)-L_{\Pi'}(s)\|\,ds.
		\end{aligned}
	\end{equation}
	For every \(t\le T\), this is bounded by the same integral over \([0,T]\). Taking the supremum and using \(\|L_\Pi(s)-L_{\Pi'}(s)\|\le\epsilon_\Pi+\epsilon_{\Pi'}\) gives
	\begin{equation}
		\begin{aligned}
			\sup_{0\le t\le T}\|A_\Pi(t,0)-A_{\Pi'}(t,0)\|
			&\le\int_0^T\|L_\Pi(s)-L_{\Pi'}(s)\|\,ds\\
			&\le T(\epsilon_\Pi+\epsilon_{\Pi'}).
		\end{aligned}
	\end{equation}
	Thus the step evolutions are uniformly Cauchy in operator norm. Since the operator space is finite-dimensional and complete, the limit
	\begin{equation}
		\widehat A(t,0):=\lim_{|\Pi|\to0}A_\Pi(t,0),
		\qquad 0\le t\le T,
	\end{equation}
	exists uniformly in \(t\) and defines a continuous operator family.
	
	\proofstep{4. Pass the integral equation to the limit.}
	
	Let \(L_{\max}=\sup_{0\le s\le T}\|L(s)\|\). Adding and subtracting \(L(s)A_\Pi(s,0)\) gives
	\begin{equation}
		\begin{aligned}
			L_\Pi(s)A_\Pi(s,0)-L(s)\widehat A(s,0)
			&=\bigl(L_\Pi(s)-L(s)\bigr)A_\Pi(s,0)\\
			&\quad+L(s)\bigl(A_\Pi(s,0)-\widehat A(s,0)\bigr).
		\end{aligned}
	\end{equation}
	The triangle inequality and submultiplicativity of the operator norm therefore give
	\begin{equation}
		\begin{aligned}
			\|L_\Pi(s)A_\Pi(s,0)-L(s)\widehat A(s,0)\|
			&\le\|L_\Pi(s)-L(s)\|\,\|A_\Pi(s,0)\|\\
			&\quad+\|L(s)\|\,\|A_\Pi(s,0)-\widehat A(s,0)\|\\
			&\le\epsilon_\Pi
			+L_{\max}\|A_\Pi(s,0)-\widehat A(s,0)\|.
		\end{aligned}
	\end{equation}
	The last inequality uses \(\|L_\Pi(s)-L(s)\|\le\epsilon_\Pi\), \(\|A_\Pi(s,0)\|\le1\), and \(\|L(s)\|\le L_{\max}\). Since \(\epsilon_\Pi\to0\) and \(A_\Pi(s,0)\to\widehat A(s,0)\) uniformly on \([0,T]\), the right-hand side tends uniformly to zero.
	
	In particular, for \(0\le t\le T\),
	\begin{equation}
		\begin{aligned}
			&\left\|\int_0^t L_\Pi(s)A_\Pi(s,0)\,ds
			-\int_0^t L(s)\widehat A(s,0)\,ds\right\|\\
			&\le\int_0^t
			\|L_\Pi(s)A_\Pi(s,0)-L(s)\widehat A(s,0)\|\,ds\\
			&\le T\left(\epsilon_\Pi+
			L_{\max}\sup_{0\le s\le T}\|A_\Pi(s,0)-\widehat A(s,0)\|\right)
			\longrightarrow0.
		\end{aligned}
	\end{equation}
	Thus the integrals converge to the integral of \(L(s)\widehat A(s,0)\). Since \(A_\Pi(t,0)\to\widehat A(t,0)\) as well, taking limits on both sides of \eqref{eq:response-step-integral} gives
	\begin{equation}
		\widehat A(t,0)=I_V+\int_0^t L(\lambda(s))\widehat A(s,0)\,ds.
	\end{equation}
	The integrand is continuous, so \(\widehat A(t,0)\) is continuously differentiable and satisfies
	\begin{equation}
		\frac{\partial}{\partial t}\widehat A(t,0)
		=L(\lambda(t))\widehat A(t,0),
		\qquad \widehat A(0,0)=I_V,
	\end{equation}
	with one-sided derivatives at the endpoints. This finite-dimensional linear initial-value problem has a unique solution.
	
	\proofstep{5. Identify the limit with the assigned stochastic response update.}
	
	Fix \(t\in(0,T]\). The step trajectories restricted to \([0,t)\) approach the corresponding prefix of \(\lambda\) uniformly. Condition (C2) and Lemma~\ref{lem:finite-evaluations} therefore imply
	\begin{equation}
		A_{a_\Pi(t)}\longrightarrow A_{a_t}
	\end{equation}
	in operator norm. By Step~2, \(A_\Pi(t,0)=A_{a_\Pi(t)}\), while Step~3 gives \(A_\Pi(t,0)\to\widehat A(t,0)\). Uniqueness of the limit yields
	\begin{equation}
		\widehat A(t,0)=A_{a_t}=A(t,0).
	\end{equation}
	This also holds at \(t=0\), where both updates are \(I_V\). Thus the assigned response evolution satisfies the differential equation established in Step~4, and applying it to \(x_0\in V\) gives the asserted evolution of \(x(t)\).
	
	For \(t<T\), let \(A(t+u,t)\) denote the response update for the segment of the trajectory from \(t\) to \(t+u\). Applying the same argument to this segment gives
	\begin{equation}
		A(t+u,t)=I_V+uL(\lambda(t))+o(u),
		\qquad u\downarrow0,
	\end{equation}
	where the remainder is measured in operator norm.
\end{proof}

For each fixed \(\lambda\), the theorem gives a single generator \(L(\lambda)\) on \(V\) that applies in every context. Let \(\gamma\) and \(\zeta\) be arbitrary preceding and subsequent procedures, with \(g=[\gamma]\) and \(z=[\zeta]\). The preceding procedure selects the input response \(x_{i,g}\), and the subsequent procedure selects the continuation at which the result is evaluated. Evaluating the common generator on a generating response \(x_{i,g}\) at any continuation gives the following expression in terms of contextual stochastic probabilities
\begin{equation}
	(L(\lambda)x_{i,g})(z,j)
	= \lim_{\tau\downarrow0}
	\frac{
		\Gamma_{\zeta\star\alpha_{\lambda,\tau}\star\gamma}(j\mid i)
		- \Gamma_{\zeta\star\gamma}(j\mid i)
	}{\tau}.
\end{equation}
The theorem thus establishes the existence of these contextual derivatives.

\section{Counterexample to joint compatibility}
\label{app:examples}

We illustrate that individual unistochasticity of the rooted kernels does not guarantee the existence of a compatible projective unitary representation, even when every procedure class is reversible.

Consider the cyclic group
\begin{equation}
	G=C_3=\{e,a,a^2\},\qquad a^3=e,
\end{equation}
with the kernel assignment
\begin{equation}
	\Gamma_e=\Gamma_{a^2}=I_2,\qquad
	\Gamma_a=\frac12\begin{pmatrix}1&1\\1&1\end{pmatrix}.
\end{equation}

All three kernels are unistochastic, as can be seen by choosing identity lifts for \(\Gamma_e\) and \(\Gamma_{a^2}\), and a Hadamard lift for \(\Gamma_a\).

Although \(a^2\) has the identity rooted kernel, it is not operationally neutral. Applying the same continuation \(a\) to both \(a^2\) and \(e\) gives
\begin{equation}
	\Gamma_{aa^2}=\Gamma_e=I_2,\qquad
	\Gamma_{ae}=\Gamma_a\ne I_2.
\end{equation}

The element \(a\) is already distinguishable from both \(e\) and \(a^2\) by its rooted kernel, without applying any subsequent procedure. Thus all three group elements are operationally distinct.

Suppose now that a compatible projective unitary representation exists. Since \(a^2=a^{-1}\), we must have
\begin{equation}
	U_{a^2}=e^{i\theta}U_a^\dagger,
\end{equation}
which implies
\begin{equation}
	\Gamma_{a^2}=\Gamma_a^{\mathsf T}.
\end{equation}
However, by construction,
\begin{equation}
	\Gamma_{a^2}=I_2,\qquad
	\Gamma_a^{\mathsf T}=\frac12\begin{pmatrix}1&1\\1&1\end{pmatrix}.
\end{equation}
Hence no compatible projective unitary representation exists, despite every rooted kernel being individually unistochastic.

\section{Common updates and the projective unitary representation}
\label{app:comm-proj-rep}
\begin{theorem}[Common updates of prepared states]
	\label{thm:common-update-proj-unit-rep}
	Let \(G\) be a procedure group with identity \(e\), where \(hg\) denotes \(g\) followed by \(h\). Fix a configuration basis \(\{|i\rangle\}_{i=1}^N\) of \(\mathcal H\), and write \(P^i=|i\rangle\langle i|\). Assume that each rooted kernel \(\Gamma_g\) is unistochastic and that \(\Gamma_e=I_N\). Suppose there exist an initial configuration \(i_*\) and a procedure \(g_*\) such that
	\begin{equation}
	\Gamma_{g_*}(j\mid i_*)>0
	\qquad\text{for every final configuration }j.
	\end{equation}
	
	Under this positive-column condition, the following are equivalent.
	\begin{enumerate}
		\item The unitary lifts \(V_g\) of the rooted kernels can be chosen, with \(V_e=I\), so that each future procedure \(h\) admits a single CPTP map \(\mathcal F_h\) on \(\mathcal B(\mathcal H)\) satisfying
		\begin{equation}
		\mathcal F_h(\rho_{i,g})=\rho_{i,hg},
		\qquad
		\rho_{i,g}=V_gP^iV_g^\dagger,
		\end{equation}
		for every initial configuration \(i\) and every preceding procedure \(g\).
		
		\item The rooted kernels admit a compatible projective unitary representation of \(G\). That is, there exist unitaries \(U_g\), with \(U_e=I\), such that
		\begin{equation}
		\Gamma_g(j\mid i)=|\langle j|U_g|i\rangle|^2,
		\qquad
		U_{hg}=e^{i\theta(h,g)}U_hU_g
		\end{equation}
		for all \(i,j\) and \(h,g\in G\).
	\end{enumerate}
	
	Moreover, for any lifts \(V_g\) and maps \(\mathcal F_h\) satisfying condition~1, the projective lifts in condition~2 can be chosen as \(U_g=V_gD_g\) with \(D_g\) diagonal and unitary. Each common update then satisfies
	\begin{equation}
	\mathcal F_h(\rho)=U_h\rho U_h^\dagger
	\qquad\text{for every density operator }\rho\text{ on }\mathcal H.
	\end{equation}
\end{theorem}

\begin{proof}
	Suppose first that the chosen lifts \(V_g\) admit common CPTP updates and that one rooted kernel has a strictly positive column. Fix a future procedure \(h\) and write
	\begin{equation}
	\mathcal F_h(\rho)=\sum_a K_a\rho K_a^\dagger.
	\end{equation}
	Whenever a pure input \(|v\rangle\) has a pure output, every vector \(K_a|v\rangle\) lies in the ray of that output. Indeed, the output is the sum of the positive operators \(K_a|v\rangle\langle v|K_a^\dagger\), so its range contains each \(K_a|v\rangle\).
	
	Taking the preceding history to be \(e\) gives
	\begin{equation}
	\mathcal F_h(P^j)=V_hP^jV_h^\dagger
	\qquad\text{for every }j.
	\end{equation}
	Thus \(K_a|j\rangle\) is proportional to \(V_h|j\rangle\) for every \(j\). Equivalently, \(K_a=V_hA_a\) for some diagonal matrix \(A_a\).
	
	Now let \(|\psi\rangle=V_{g_*}|i_*\rangle\). The positive-column condition gives
	\begin{equation}
	|\psi_j|^2=\Gamma_{g_*}(j\mid i_*)>0
	\qquad\text{for every }j.
	\end{equation}
	The common update sends \(|\psi\rangle\langle\psi|\) to the pure state \(\rho_{i_*,hg_*}\). Hence the vectors \(K_a|\psi\rangle\) are collinear, and applying \(V_h^\dagger\) shows that the vectors \(A_a|\psi\rangle\) are collinear as well. On diagonal matrices, the linear map \(A\mapsto A|\psi\rangle\) is injective, since the \(j\)th component is \(A_{jj}\psi_j\) and every \(\psi_j\) is nonzero. Consequently, the matrices \(A_a\) are all proportional. Combining the proportional Kraus operators gives
	\begin{equation}
	\mathcal F_h(\rho)=U_h\rho U_h^\dagger,
	\qquad U_h=V_hD_h
	\end{equation}
	for a diagonal matrix \(D_h\). Trace preservation gives \(U_h^\dagger U_h=I\), so \(U_h\) and \(D_h\) are unitary. This criterion for the unitarity of an individual channel was proved by Reich, Gualdi, and Koch~\cite[Appendix]{ReichGualdiKoch2013}.
	
	It remains to prove projective composition. For every initial configuration \(i\) and preceding history \(r\), the common-update property gives
	\begin{equation}
	(\mathcal F_h\circ\mathcal F_g)(\rho_{i,r})
	=\rho_{i,hgr}
	=\mathcal F_{hg}(\rho_{i,r}).
	\end{equation}
	Thus \(U_{hg}^\dagger U_hU_g\) fixes every prepared ray. Taking \(r=e\) shows that it fixes every configuration basis ray and is therefore diagonal. It also fixes the ray of \(|\psi\rangle\). Since every component of \(|\psi\rangle\) is nonzero, all its diagonal phases must agree. Hence
	\begin{equation}
	U_{hg}=e^{i\theta(h,g)}U_hU_g.
	\end{equation}
	The same argument applied to \(U_e\) allows us to choose \(U_e=I\). Finally, \(U_g=V_gD_g\) changes only the column phases, so each \(U_g\) realizes the same prepared states and the same rooted kernel as \(V_g\).
	
	Conversely, suppose a compatible projective choice \(U_g\) exists. Take \(V_g=U_g\) and define \(\mathcal F_h(\rho)=U_h\rho U_h^\dagger\). The projective phase cancels in conjugation, giving
	\begin{equation}
	\mathcal F_h(\rho_{i,g})
	=U_hU_gP^iU_g^\dagger U_h^\dagger
	=U_{hg}P^iU_{hg}^\dagger
	=\rho_{i,hg}
	\qquad\text{for every }i,g.
	\end{equation}
	This direction holds for arbitrary supports of the rooted kernels.
\end{proof}

\section{The quantum encoding and its Hamiltonian generator}
\label{app:quantum}

This appendix derives the von Neumann equation for the lifted density matrices from the compatible projective unitary representation of the procedure group and the probability-level continuity conditions of Appendix~\ref{app:response-time}. We impose no additional continuity or differentiability assumptions on the unitary representatives chosen in the lift. The required regularity of the induced quantum updates is derived from the continuity of the experimental probabilities.

We first establish a fixed linear encoding \(B\) relating predictive responses to their assigned density matrices. This encoding transfers the common response update to unitary conjugation. We then show that its generator has commutator form with a continuously chosen Hermitian matrix \(H(\lambda)\). Consequently, the lifted density matrices \(\rho(t)=Bx(t)\) satisfy
\begin{equation}
i\hbar\,\dot\rho(t)=[H(\lambda(t)),\rho(t)].
\end{equation}

\begin{theorem}[A quantum encoding of predictive responses]
\label{thm:quantum-encoding}
Suppose the procedure monoid of Appendix~\ref{app:operational} is a group \(G\). Use its rooted kernels \(\Gamma_g\) and take both the preceding classes and the continuations in \(G\). Suppose there are unitaries \(U_g\in U(N)\), normalized by \(U_e=I_N\), such that
\begin{equation}
\Gamma_g(j\mid i)=|(U_g)_{ji}|^2,\qquad
U_{hg}=e^{i\theta(h,g)}U_hU_g .
\end{equation}
Put
\begin{equation}
P^i=|i\rangle\langle i|,\qquad
\rho_i(g)=U_gP^iU_g^\dagger,\qquad
S=\operatorname{span}_{\mathbb R}\{\rho_i(g):i,g\}.
\end{equation}
Then:
\begin{enumerate}
\item For an initial distribution \(p\), the density matrix \(\rho_p(g)=\sum_i p_i\rho_i(g)\) reproduces both rooted and continuation probabilities:
\begin{equation}
\operatorname{diag}\rho_p(g)=\Gamma_gp,\qquad
[\Gamma_{rg}p]_j=\operatorname{Tr}(E_r^j\rho_p(g)),
\quad E_r^j=U_r^\dagger P^jU_r.
\end{equation}
\item The common update is \(\rho_p(hg)=U_h\rho_p(g)U_h^\dagger\).
\item There is a linear isomorphism
\begin{equation}
B:V\longrightarrow S,\qquad Bx_{i,g}=\rho_i(g),
\end{equation}
satisfying
\begin{equation}
BA_hB^{-1}(Q)=U_hQU_h^\dagger\quad(Q\in S).
\end{equation}
In particular, \(\dim V=\dim S\le N^2\).
\end{enumerate}
\end{theorem}

\begin{proof}
The projective phases cancel in conjugation. Thus
\begin{equation}
\rho_i(hg)=U_h\rho_i(g)U_h^\dagger,
\end{equation}
and
\begin{equation}
\operatorname{Tr}(E_r^j\rho_i(g))
=|(U_rU_g)_{ji}|^2
=\Gamma_{rg}(j\mid i)=x_{i,g}(r,j).
\end{equation}
Linearity gives the assertions for mixtures.

It remains to prove that assigning a density matrix to each generating response respects exactly its linear relations. Since \(U_{r^{-1}}\) equals \(U_r^\dagger\) up to phase,
\begin{equation}
E_r^j=\rho_j(r^{-1}).
\end{equation}
The effects \(E_r^j\) therefore span the same real matrix space \(S\) as the prepared states.

For a finite real combination \(Q=\sum_\ell c_\ell\rho_{i_\ell}(g_\ell)\), linearity gives
\begin{equation}
	\begin{aligned}
		\operatorname{Tr}(E_r^j Q)
		&=\sum_\ell c_\ell
		\operatorname{Tr}\!\left(E_r^j \rho_{i_\ell}(g_\ell)\right)\\
		&=\sum_\ell c_\ell x_{i_\ell,g_\ell}(r,j)\\
		&=\left(\sum_\ell c_\ell x_{i_\ell,g_\ell}\right)(r,j)
		\qquad \text{for every } r,j.
	\end{aligned}
\end{equation}
The response combination therefore vanishes exactly when \(Q\) is orthogonal to every \(E_r^j\) in the Hilbert--Schmidt inner product. Since these effects span \(S\), this is equivalent to orthogonality to all of \(S\). For \(Q\in S\), this holds exactly when \(Q=0\), as taking the inner product with \(Q\) gives \(\operatorname{Tr}(Q^2)=0\). Thus
\begin{equation}
	\sum_\ell c_\ell x_{i_\ell,g_\ell}=0
	\quad\Longleftrightarrow\quad
	\sum_\ell c_\ell\rho_{i_\ell}(g_\ell)=0.
\end{equation}

An element \(x\in V\) may have more than one expansion as a linear combination of prepared responses. For any such expansion, define
\begin{equation}
B\!\left(\sum_\ell c_\ell x_{i_\ell,g_\ell}\right)
:=\sum_\ell c_\ell \rho_{i_\ell}(g_\ell).
\end{equation}
If two expansions give the same \(x\), their difference is zero. By the equivalence just proved, the corresponding difference of matrices is also zero. Thus \(Bx\) is independent of the expansion, and \(B\) is linear by construction. The reverse implication shows that \(Bx=0\) forces \(x=0\), so \(B\) is injective. It is also surjective because the matrices \(Bx_{i,g}=\rho_i(g)\) span \(S\). Hence \(B:V\to S\) is a linear isomorphism.

To see how \(B\) relates the two descriptions of a procedure \(h\), consider its action on a prepared response:
\begin{equation}
B(A_hx_{i,g})
=B(x_{i,hg})
=\rho_i(hg)
=U_h\rho_i(g)U_h^\dagger
=U_h B(x_{i,g})U_h^\dagger.
\end{equation}
Both sides are linear in the response, so this identity holds for every \(x\in V\). Taking \(x=B^{-1}(Q)\) gives \(BA_hB^{-1}(Q)=U_hQU_h^\dagger\) for every \(Q\in S\).

Finally, the isomorphism gives \(\dim_{\mathbb R}V=\dim_{\mathbb R}S\). Since \(S\) is a real subspace of \(\operatorname{Herm}(\mathbb C^N)\), whose real dimension is \(N^2\), it follows that \(\dim_{\mathbb R}V\le N^2\).

\end{proof}

\begin{lemma}[The commutator form of a matrix generator]
\label{lem:inner-derivation} 
Let \(\mathcal M\subseteq M_N(\mathbb C)\) be a complex linear space containing \(I_N\) and closed under matrix multiplication and Hermitian conjugation. If a complex linear map \(\mathcal D:\mathcal M\to\mathcal M\) satisfies the product rule and preserves Hermitian conjugation,
\begin{equation}
\mathcal D(QR)=\mathcal D(Q)R+Q\mathcal D(R),\qquad
\mathcal D(Q^\dagger)=\mathcal D(Q)^\dagger,
\end{equation}
then, for any fixed \(\hbar>0\), there is a Hermitian matrix \(H\in\mathcal M\) such that
\begin{equation}
\mathcal D(Q)=-\frac{i}{\hbar}[H,Q]\qquad(Q\in\mathcal M).
\end{equation}
\end{lemma}

\begin{proof}
	Since \(\mathcal M\) is a unital matrix algebra closed under Hermitian conjugation and is automatically closed in the weak operator topology by finite-dimensionality, it is a \(W^*\)-algebra. Sakai's theorem therefore gives \(\mathcal D(Q)=[J,Q]\) for some \(J\in\mathcal M\) \cite[Theorem~1]{Sakai1966}. The Hermitian-conjugation identity implies that \(J+J^\dagger\) commutes with every matrix in \(\mathcal M\). Replacing \(J\) by \((J-J^\dagger)/2\) therefore leaves the commutator unchanged, and \(H=i\hbar(J-J^\dagger)/2\) is Hermitian.
\end{proof}

\begin{theorem}[The Hamiltonian generator of the quantum response action]
\label{thm:hamiltonian-generator} 
Assume the probability-level conditions (C1)--(C2) of Appendix~\ref{app:response-time}, together with the compatible projective unitary representation of Eq.~\eqref{eq:comp-proj-unit-rep}.

There is a continuous assignment of Hermitian matrices \(H(\lambda)\) such that
\begin{equation}
BL(\lambda)B^{-1}(Q)
=-\frac{i}{\hbar}[H(\lambda),Q]\qquad(Q\in S).
\label{eq:hamiltonian-generator}
\end{equation}
For a constant configuration, the response action on \(S\) is implemented by \(U_\lambda(\tau)=e^{-i\tau H(\lambda)/\hbar}\):
\begin{equation}
BA_\lambda(\tau)B^{-1}(Q)=U_\lambda(\tau)Q\,U_\lambda(\tau)^\dagger .
\end{equation}
For a continuous environmental trajectory and a physical initial response \(x_0\), the density matrices \(\rho(t)=BA(t,0)x_0\) satisfy
\begin{equation}
i\hbar\,\dot\rho(t)=[H(\lambda(t)),\rho(t)].
\end{equation}
\end{theorem}

\begin{proof}
Theorem~\ref{thm:quantum-encoding} provides a fixed linear isomorphism \(B:V\to S\) satisfying
\begin{equation}
BA_hB^{-1}(Q)=U_hQU_h^\dagger,\qquad Q\in S.
\end{equation}
Both \(B\) and \(B^{-1}\) are bounded because \(V\) and \(S\) are finite-dimensional. Using induced operator norms, for \(a,b\in G\),
\begin{equation}
\bigl\|B(A_b-A_a)B^{-1}\bigr\|
\le \|B\|\,\|B^{-1}\|\,\|A_b-A_a\|.
\end{equation}
Thus operator-norm continuity transfers through the fixed encoding \(B\). In particular, Theorem~\ref{thm:response-dynamics} implies that the update
\begin{equation}
\mathcal T_\lambda(\tau):=BA_\lambda(\tau)B^{-1}
\end{equation}
depends jointly continuously on the environmental configuration \(\lambda\) and duration \(\tau\), as an operator on \(S\).

To apply Lemma~\ref{lem:inner-derivation}, let \(\mathcal M\) be the complex linear span of \(I_N\) and all finite products of matrices in \(S\). It is closed under multiplication and Hermitian conjugation.

For fixed \((\lambda,\tau)\), let \(U\) be a unitary implementing \(\mathcal T_\lambda(\tau)\) by conjugation on \(S\). Conjugation by \(U\) fixes \(I_N\) and preserves multiplication, so for \(Q_1,\ldots,Q_m\in S\),
\begin{equation}
	U(Q_1\cdots Q_m)U^\dagger
	=
	\mathcal T_\lambda(\tau)(Q_1)\cdots
	\mathcal T_\lambda(\tau)(Q_m).
\end{equation}
Each factor on the right belongs to \(S\). Thus conjugation by \(U\) maps \(\mathcal M\) into itself, and the formula determines its action on every product from its action on \(S\). By linearity, this determines the action on all of \(\mathcal M\). We use \(\mathcal T_\lambda(\tau)\) for this extension as well.

The composition law on \(S\) determines the composition law on \(\mathcal M\), since both sides fix \(I_N\) and preserve multiplication. For \(\tau,\sigma\ge0\),
\begin{equation}
	\mathcal T_\lambda(\tau+\sigma)
	=
	\mathcal T_\lambda(\tau)\mathcal T_\lambda(\sigma),
	\qquad
	\mathcal T_\lambda(0)=\operatorname{id}_{\mathcal M}.
\end{equation}

For each fixed product \(Q_1\cdots Q_m\), its image is jointly continuous in \((\lambda,\tau)\), because each factor \(\mathcal T_\lambda(\tau)(Q_k)\) is continuous and matrix multiplication is continuous. Choose a basis of \(\mathcal M\) from \(I_N\) and these products. Continuity of the images of the finitely many basis elements gives operator-norm continuity of the extension on \(\mathcal M\).

The constant-configuration argument in the proof of Theorem~\ref{thm:response-dynamics} applies to the jointly continuous family \(\mathcal T_\lambda(\tau)\) on the finite-dimensional space \(\mathcal M\), using its composition law and its identity value at zero duration. It gives a right derivative of the conjugation action,
\begin{equation}
	\mathcal D_\lambda(Q)
	=
	\lim_{\tau\downarrow0}
	\frac{\mathcal T_\lambda(\tau)(Q)-Q}{\tau},
	\qquad Q\in\mathcal M,
\end{equation}
where \(\mathcal D_\lambda\) is complex-linear, since each \(\mathcal T_\lambda(\tau)\) is complex-linear, and the assignment \(\lambda\mapsto\mathcal D_\lambda\) is continuous.

For \(Q,R\in\mathcal M\), the product identity established above gives
\begin{equation}
	\begin{aligned}
		\frac{\mathcal T_\lambda(\tau)(QR)-QR}{\tau}
		=
		\frac{\mathcal T_\lambda(\tau)(Q)-Q}{\tau}\,
		\mathcal T_\lambda(\tau)(R)
		+Q\,\frac{\mathcal T_\lambda(\tau)(R)-R}{\tau}.
	\end{aligned}
\end{equation}
Taking \(\tau\downarrow0\), using the established differentiability of \(\mathcal T_\lambda(\tau)\) and \(\mathcal T_\lambda(0)=\operatorname{id}_{\mathcal M}\), gives
\begin{equation}
	\mathcal D_\lambda(QR)
	=\mathcal D_\lambda(Q)R+Q\mathcal D_\lambda(R).
\end{equation}

At each fixed duration, unitary conjugation also gives
\begin{equation}
	\mathcal T_\lambda(\tau)(Q^\dagger)
	=UQ^\dagger U^\dagger
	=(UQU^\dagger)^\dagger
	=\bigl(\mathcal T_\lambda(\tau)(Q)\bigr)^\dagger.
\end{equation}
Consequently,
\begin{equation}
	\frac{\mathcal T_\lambda(\tau)(Q^\dagger)-Q^\dagger}{\tau}
	=
	\left(
	\frac{\mathcal T_\lambda(\tau)(Q)-Q}{\tau}
	\right)^\dagger.
\end{equation}
Taking the limit and using continuity of Hermitian conjugation gives
\begin{equation}
	\mathcal D_\lambda(Q^\dagger)
	=\mathcal D_\lambda(Q)^\dagger.
\end{equation}

Lemma~\ref{lem:inner-derivation} therefore supplies a Hermitian matrix \(H(\lambda)\in\mathcal M\) with \(\mathcal D_\lambda=-i[H(\lambda),\cdot]/\hbar\).

To choose \(H(\lambda)\) continuously, consider the fixed real-linear assignment \(H\mapsto F(H)\). For each Hermitian \(H\in\mathcal M\), the operator \(F(H)\) acts on matrices \(Q\in\mathcal M\) by
\begin{equation}
	F(H)(Q):=-\frac{i}{\hbar}[H,Q].
\end{equation}
Set \(K:=\ker F\).

Using the inner product \(\operatorname{Tr}(H_1H_2)\), every Hermitian matrix in \(\mathcal M\) decomposes uniquely as
\begin{equation}
	H=H_K+H_\perp,\qquad H_K\in K,\quad H_\perp\in K^\perp.
\end{equation}
Restricting \(F\) to \(K^\perp\) therefore gives a real-linear isomorphism onto \(\operatorname{im}F\).

Choose a real basis of \(K^\perp\) and use its images under \(F\) as a basis of \(\operatorname{im}F\). This identifies both spaces with \(\mathbb R^d\), where \(d=\dim_{\mathbb R}K^\perp\). The coordinate identifications are homeomorphisms by the real version of Theorem~1.21(a)~\cite{Rudin1991}. In these coordinates, \(F|_{K^\perp}\) is the identity map, so its inverse is continuous.

Lemma~\ref{lem:inner-derivation} ensures that \(\mathcal D_\lambda\) lies in \(\operatorname{im}F\). Since \(\mathcal D_\lambda\) varies continuously, the choice
\begin{equation}
	H(\lambda)=\left(F|_{K^\perp}\right)^{-1}(\mathcal D_\lambda)
\end{equation}
is continuous in \(\lambda\).

For \(Q\in S\), differentiating the original definition of \(\mathcal T_\lambda(\tau)\) gives
\begin{equation}
	\begin{aligned}
		\mathcal D_\lambda(Q)
		&=\left.\frac{d}{d\tau}
		\left(BA_\lambda(\tau)B^{-1}(Q)\right)
		\right|_{\tau=0^+}\\
		&=BL(\lambda)B^{-1}(Q),
	\end{aligned}
\end{equation}
since \(B\) and \(B^{-1}\) are fixed continuous linear maps. Restricting the commutator identity to \(S\) therefore gives Eq.~\eqref{eq:hamiltonian-generator}.

The constant-configuration argument also establishes that \(\mathcal T_\lambda(\tau)=e^{\tau\mathcal D_\lambda}\). Using the commutator form of \(\mathcal D_\lambda\), we obtain
\begin{equation}
	\begin{aligned}
		BA_\lambda(\tau)B^{-1}(Q)
		&=e^{\tau\mathcal D_\lambda}(Q)\\
		&=e^{-i\tau H(\lambda)/\hbar}\,Q\,e^{i\tau H(\lambda)/\hbar},
		\qquad Q\in S.
	\end{aligned}
\end{equation}

Thus \(U_\lambda(\tau)=e^{-i\tau H(\lambda)/\hbar}\) implements the constant-configuration response update by unitary conjugation. Finally, applying the fixed linear encoding \(B\) to the response equation of Theorem~\ref{thm:response-dynamics} gives the time-dependent von Neumann equation, as in Section~\ref{sec:von-neumann}.
\end{proof}

Recall that \(S\) is the real linear span of the states \(U_gP^iU_g^\dagger\) supplied by the chosen projective representation of \(G\). We have not assumed that these states span all Hermitian matrices, or that the represented procedures produce every pure state. For example, if the represented unitaries are permutation matrices, \(S\) is only the space of diagonal matrices. The freedom in the Hamiltonian therefore depends on which matrices commute with \(S\), as described below.

\begin{corollary}[The Hamiltonian freedom left by the realized state family]
	\label{cor:hamiltonian-freedom}
Fix a quantum encoding \(B:V\to S\), and let \(H_1\) implement a given generator on \(S\). A Hermitian matrix \(H_2\) implements the same generator if and only if \([H_2-H_1,Q]=0\) for every \(Q\in S\). If \(S\) generates \(M_N(\mathbb C)\), this difference is a scalar multiple of \(I_N\). This holds, in particular, when \(S=\operatorname{Herm}(\mathbb C^N)\).
\end{corollary}

\begin{proof}
Write \(\Delta H=H_2-H_1\). For each \(Q\in S\), the difference between the infinitesimal evolutions prescribed by \(H_2\) and \(H_1\) is
\begin{equation}
\frac{1}{i\hbar}[H_2,Q]-\frac{1}{i\hbar}[H_1,Q]
=\frac{1}{i\hbar}[\Delta H,Q].
\end{equation}
Since \(H_1\) implements the given generator on \(S\), \(H_2\) implements that same generator precisely when this difference vanishes for every \(Q\in S\).

Suppose, then, that \(\Delta H\) commutes with every \(Q\in S\). The identity
\begin{equation}
[\Delta H,XY]=[\Delta H,X]Y+X[\Delta H,Y]
\end{equation}
shows that whenever \(\Delta H\) commutes with two matrices, it also commutes with their product. Repeated application gives commutation with every finite product of elements of \(S\), and linearity gives commutation with every complex linear combination of those products. If \(S\) generates \(M_N(\mathbb C)\) as a complex algebra, \(\Delta H\) therefore commutes with every \(N\times N\) matrix.

To see why this forces \(\Delta H\) to be scalar, choose an orthonormal eigenbasis \(\{|u_j\rangle\}\) of \(\Delta H\), with eigenvalues \(d_j\). In particular, \(\Delta H\) commutes with each matrix \(|u_j\rangle\langle u_k|\), so
\begin{equation}
0=[\Delta H,|u_j\rangle\langle u_k|]
=(d_j-d_k)|u_j\rangle\langle u_k|.
\end{equation}
Thus \(d_j=d_k\) for every \(j,k\), and \(\Delta H=cI_N\) for some \(c\in\mathbb R\). Every such scalar shift implements the same generator because \([cI_N,Q]=0\) for every \(Q\).

Finally, if \(S=\operatorname{Herm}(\mathbb C^N)\), every complex matrix \(X\) can be written as \(X=Q_1+iQ_2\), where \(Q_1=(X+X^\dagger)/2\) and \(Q_2=(X-X^\dagger)/(2i)\) both belong to \(S\). Hence \(S\) already spans \(M_N(\mathbb C)\) over \(\mathbb C\), and the scalar conclusion applies.
\end{proof}

The contextual stochastic probabilities determine the evolution of the realized density matrices in \(S\). However, there remains freedom in choosing a Hamiltonian that implements this evolution, as is characterized by Corollary~\ref{cor:hamiltonian-freedom}. The choice \(H(\lambda)\in K^\perp\) in the proof of Theorem~\ref{thm:hamiltonian-generator} selects a unique, continuous representative from the Hermitian matrices in \(\mathcal M\) that implement this evolution. Similarly, two unitaries \(U\) and \(\widetilde U\) implement the same action on \(S\) precisely when
\begin{equation}
	\widetilde U=UW,\qquad [W,Q]=0\quad\text{for every }Q\in S,
\end{equation}
for some unitary \(W\). If \(S\) generates the full matrix algebra \(M_N(\mathbb C)\), then necessarily
\begin{equation}
	W=e^{i\theta}I_N,
\end{equation}
and the two unitaries differ only by a global phase.

A sufficient condition for \(S\) to generate \(M_N(\mathbb C)\) can be checked directly from the rooted transition probabilities. Fix an initial configuration \(i\). Suppose a single procedure \(g_*\in G\) gives positive probability to every final configuration,
\begin{equation}
	\Gamma_{g_*}(j\mid i)>0
	\qquad\text{for every }j=1,\ldots,N.
	\label{eq:positive-kernel-column}
\end{equation}
Write \(|\psi\rangle=U_{g_*}|i\rangle\). Then every amplitude \(\psi_j=\langle j|\psi\rangle\) is nonzero because \(|\psi_j|^2=\Gamma_{g_*}(j\mid i)\). The realized state \(Q=|\psi\rangle\langle\psi|\) belongs to \(S\), as does each configuration projector \(P^j\) by taking the empty procedure. The algebra \(\mathcal M\) generated by \(S\) therefore contains
\begin{equation}
	P^j Q P^k
	=\psi_j\overline{\psi_k}\,|j\rangle\langle k|
	\qquad (1\leq j,k\leq N).
\end{equation}
Dividing by the nonzero coefficient gives every matrix unit \(|j\rangle\langle k|\), so \(\mathcal M=M_N(\mathbb C)\). For the fixed encoding \(B\), the Hamiltonians implementing the same generator at \(\lambda\) thus differ by \(c(\lambda)I_N\), with \(c(\lambda)\in\mathbb R\), and the unitaries implementing the same update on \(S\) differ by a global phase.


\begin{thebibliography}{9}
	\bibitem{Barandes2025}
	J.~A.~Barandes,
	\emph{The Stochastic-Quantum Correspondence},
	Philosophy of Physics \textbf{3}(1), 8 (2025).
	\href{https://doi.org/10.31389/pop.186}{doi:10.31389/pop.186}.
	\href{https://arxiv.org/abs/2302.10778}{arXiv:2302.10778} [quant-ph].
	
	\bibitem{Barandes2025Indivisible}
	J.~A.~Barandes,
	\emph{Quantum Systems as Indivisible Stochastic Processes},
	Studies in History and Philosophy of Science \textbf{119}, 102213 (2026).
	\href{https://doi.org/10.1016/j.shpsa.2026.102213} {doi:10.1016/j.shpsa.2026.102213}.
	\href{https://arxiv.org/abs/2507.21192}{arXiv:2507.21192} [quant-ph].
	
	\bibitem{Doukas2026}
	J.~Doukas,
	\emph{On the emergence of quantum mechanics from stochastic processes},
	\href{https://arxiv.org/abs/2602.22095}{arXiv:2602.22095} [quant-ph] (2026).
	
\bibitem{DoukasPhaseInformation}
J.~Doukas,
\emph{Phase information and measurement in the Stochastic--Quantum correspondence},
\href{https://arxiv.org/abs/2611.32578}{arXiv:2611.32578} [quant-ph] (2026).
	
\bibitem{Rudin1991}
W. Rudin,
\emph{Functional Analysis}, 2nd ed.,
McGraw--Hill, New York, 1991.

\bibitem{ReichGualdiKoch2013}
D.~M.~Reich, G.~Gualdi, and C.~P.~Koch,
\emph{Minimum number of input states required for quantum gate characterization},
Physical Review A \textbf{88}, 042309 (2013).
\url{https://doi.org/10.1103/PhysRevA.88.042309}.

\bibitem{Sakai1966}
S. Sakai,
\emph{Derivations of \(W^*\)-algebras},
Annals of Mathematics \textbf{83} (1966), 273--279.
\url{https://doi.org/10.2307/1970432}.

\end{thebibliography}
\end{document}